\newif\ifConference
\newif\ifJournal
\newif\ifAnonymous
\newif\ifAppendix
\newif\ifFinal

\Conferencetrue
\Appendixtrue
\Finaltrue

\documentclass[twoside,leqno,twocolumn]{article}
\usepackage[letterpaper]{geometry}
\usepackage{siamproceedings}

\usepackage[utf8]{inputenc}
\usepackage{amsmath}
\usepackage{amssymb}
\usepackage{etex}
\usepackage{enumerate}
\usepackage{mathtools}
\usepackage{graphicx}
\usepackage{multirow}
\usepackage[table]{xcolor}
\usepackage{tikz}
\usetikzlibrary{arrows.meta,graphs,calc,positioning,shapes.geometric}
\usepackage{array}
\usepackage{colortbl}
\usepackage{placeins}
\usepackage{nicefrac}
\usepackage{tabularx}
\usepackage[T1]{fontenc}
\usepackage{etoolbox}
\usepackage{paralist}
\usepackage{booktabs}
\usepackage{xspace}
\hypersetup{
	colorlinks,
	linkcolor={red!50!black},
	citecolor={blue!90!black!80},
	urlcolor={blue!80!black}
}
\usepackage{lineno}
\ifFinal
\usepackage[disable]{todonotes}
\else
\usepackage[notref, notcite]{showkeys}
\usepackage{todonotes}
\fi

\usetikzlibrary{patterns}
\usetikzlibrary{positioning}
\usetikzlibrary{calc}

\usepackage{etoolbox}
\newcommand{\appendixproofs}{}
\newcommand{\toappendix}[1]{\gappto{\appendixproofs}{#1}}
\toappendix{
	
	\section{Appendix}
	
	\setcounter{section}{0}
}

\NewDocumentCommand{\thmtoappendix}{m m +m +m +m O{} O{}}{
	\begin{#1}[$\bigstar$]
		\label{#2}
		#3
	\end{#1}
	\notblank{#4}{
		\ifblank{#7}{
			\begin{proof}
			}
			#4#6
			\ifblank{#7}{
			\end{proof}
		}
	}{}
	\toappendix{
		\section{Proof of~\Cref{#2}}
		\label{app:#2}
		\renewcommand\thetheorem{\ref{#2}}
		\renewcommand\theproposition{\ref{#2}}
		\renewcommand\theclaim{1}
		\begin{#1}
			#3
		\end{#1}
		\ifblank{#7}{
			\begin{proof}
			}
			#4#5
			\ifblank{#7}{
			\end{proof}
		}
	}
}

\newsiamthm{rr}{Reduction Rule}

\newsiamthm{clm}{Claim}
\newsiamthm{observ}{Observation}
\newsiamthm{claim}{Claim}
\newenvironment{claimproof}{\begin{proof}}{\end{proof}}

\newcommand{\kommentar}[1]{}
\newcommand{\Oh}{\ensuremath{\mathcal{O}}}

\newcommand{\proofpara}[1]{\smallskip
	
	\noindent\textit{#1.}}

\DeclareMathOperator{\anc}{anc}

\newcommand{\w}{{\ensuremath{\omega}}\xspace}

\newcommand{\Wh}[1]{\ensuremath{{\mathrm{W}[#1]}}\xspace}
\newcommand{\NP}{{\ensuremath{{\mathrm{NP}}}}\xspace}
\renewcommand{\P}{{\ensuremath{{\mathrm{P}}}\xspace}}

\newcommand{\FPT}{\ensuremath{{\mathrm{FPT}}}\xspace}

\newcommand{\XP}{\ensuremath{{\mathrm{XP}}}\xspace}

\newcommand{\Net}{{\ensuremath{{N}}}\xspace}

\newcommand{\PDsub}[1]{{\mathrm{PD}_{#1}}\xspace}

\crefname{section}{Sec.}{Secs.}
\crefname{lemma}{Lem.}{Lems.}
\crefname{proposition}{Prop.}{Props.}
\crefname{observation}{Obs.}{Obs.}
\crefname{theorem}{Thm.}{Thms.}
\crefname{rrule}{Rule}{Rules}
\crefname{figure}{Fig.}{Figs.}

\newcommand{\problemdef}[3]{%
	\begin{quote}
		\begin{minipage}{0.48\textwidth}
			\normalsize\textsc{#1}\smallskip
			
			\begin{tabularx}{\textwidth}{@{}l@{\hspace{3pt}}X}
				\normalsize\textbf{Input:} & \normalsize#2 \\
				\normalsize\textbf{Task:}  & \normalsize#3
			\end{tabularx}
		\end{minipage}
	\end{quote}
}

\newcommand{\PROB}[1]{{{\normalfont\textsc{#1}}}\xspace}

\newcommand{\SC}{\PROB{Set Cover}}
\newcommand{\KP}{\PROB{Knapsack}}

\newcommand{\IS}{\PROB{Independent Set}}

\ifAnonymous

	\author{Anonymous Author(s)\thanks{Anonymous Affiliation(s); anonymous.author@affiliation.edu; www.HomepageOfAnonymousAuthor.com; Orcid information;\\ Anonymous funding information}}

\else

	\author{Jannik Schestag\thanks{University of Bergen, Bergen, Norway; \email{j.schestag@uib.no}; \url{www.JannikSchestag.eu}; ORCID: \href{https://orcid.org/0000-0001-7767-2970}{0000-0001-7767-2970}. Funded by ERC Advanced Grant, New Horizons of Parameterized Complexity (NewPC), Grant ID 101199930.}}

\fi

\date{}

\ifAnonymous
	\hypersetup{
		pdfauthor={},
		pdftitle={Budgeted Phylogenetic Network Diversity Revisited},
		pdfkeywords={phylogenetic diversity, phylogenetic networks, parameterized complexity, switching trees}}
\else
	\hypersetup{
		pdfauthor={Jannik Schestag},
		pdftitle={Budgeted Phylogenetic Network Diversity Revisited},
		pdfkeywords={phylogenetic diversity, phylogenetic networks, parameterized complexity, switching trees}}
\fi

\providecommand{\ccsdesc}[1]{}
\ccsdesc{Applied computing~Computational biology}
\ccsdesc{Theory of computation~Fixed parameter tractability}

\newcommand{\bMAPPD}{\PROB{b-MAP-PD}}
\newcommand{\bNetPD}{\PROB{b-Network-PD}}
\newcommand{\bMaxTreePD}{\PROB{b-Max-Tree-PD}}
\newcommand{\bMinTreePD}{\PROB{b-Min-Tree-PD}}
\newcommand{\MinTreePD}{\PROB{Min-Tree-PD}}
\newcommand{\bAvgTreePD}{\PROB{b-Avg-Tree-PD}}
\newcommand{\AvgTreePD}{\PROB{Avg-Tree-PD}}

\newcommand{\MapPD}{\ensuremath{\mathrm{PD}^{\mathrm{ap}}_\Net}}
\newcommand{\NetPD}{\ensuremath{\mathrm{PD}^{\mathrm{Net}}_{\Net,p}}}
\newcommand{\AvgPDsub}[1]{\ensuremath{\mathrm{PD}^{\mathrm{avg}}_{#1}}}
\newcommand{\AvgPD}{\AvgPDsub{\Net}}
\newcommand{\MaxPD}{\ensuremath{\mathrm{PD}^{\mathrm{max}}_\Net}}
\newcommand{\MinPD}{\ensuremath{\mathrm{PD}^{\mathrm{min}}_\Net}}

\usepackage{hyphenat}
\definecolor{resultgreen}{HTML}{EAF4B0}
\definecolor{resultyellow}{HTML}{D9EAD3}
\definecolor{resultorange}{HTML}{EFE2BC}

\newcolumntype{Y}{>{\centering\arraybackslash}X}

\title{Budgeted Phylogenetic Network Diversity Revisited}

\begin{document}

\maketitle
\fancyfoot[R]{\scriptsize{Copyright \textcopyright\ 2026\\
		Copyright for this paper is retained by author.}}

\begin{abstract}
	Phylogenetic diversity (PD) is a prominent measure for quantifying the biodiversity of a set of taxa (species).
	Although, among same-sized sets of taxa, phylogenetic diversity can be optimized in polynomial time on trees, optimizing PD in phylogenetic networks becomes \NP-hard under most definitions.
	We provide a systematic parameterized complexity analysis of evaluating and optimizing five such measures in the light of the budget and the solution size parameter: all-paths~PD, network~PD, average-tree~PD, minimum-tree~PD, and maximum-tree~PD.
	
	For evaluation, we show that minimum-tree phylogenetic diversity is fixed-parameter tractable in the size of the evaluated taxon set, whereas average-tree phylogenetic diversity is $\#\Wh{1}$-hard but belongs to $\XP$ for this parameter.
	For optimization, we show that maximum-tree phylogenetic diversity is fixed-parameter tractable in the budget~$B$, with subexponential running time $\Oh^*(2^{\Oh(\sqrt{B})})$;
	This affirmatively answers a question of Holtgrefe and Schestag~[ArXiv:2605.23319].
	For each of the other four measures, optimization with respect to~$B$ is $\Wh{1}$-hard, but belongs to~$\XP$.
	We further investigate the classical complexity of the optimization problems and show that minimum- and average-tree phylogenetic diversity are $\Sigma_2^p$-hard and thus not in \NP, unless the polynomial hierarchy collapses.
	Together, our results settle the fixed-parameter tractability frontier for these measures with respect to the budget, the solution size and the size of the evaluated set.
\end{abstract}

\section{Introduction}
\label{sec:intro}

Conservation planning under limited resources inevitably requires prioritizing some species over others, an issue that has fittingly been called the ``agony of choice''~\cite{VaneWrightEtAl1991}.
Making such choices is difficult because the number of preserved species alone does not indicate how much evolutionary variety they represent.
To capture this variety, Faith introduced \emph{phylogenetic diversity} as a proxy of the diversity of features represented by a collection of species~\cite{Faith1992}.

A phylogenetic tree represents the evolutionary history of a set of present-day species, or \emph{taxa}, which occur as its leaves.
Its arcs represent ancestral lineages and are assigned weights quantifying change in genomic material.
The phylogenetic diversity of a set~$A$ of taxa is the total weight of the arcs belonging to a path from the root to any taxon in~$A$~\cite{Faith1992}.
Thus, preserving several distantly related taxa generally yields greater phylogenetic diversity than preserving the same number of closely related taxa.

Phylogenetic diversity has two particularly appealing aspects.
First, large-scale phylogenetic information has become increasingly accessible, with synthetic resources such as the Open Tree of Life combining published phylogenies and taxonomic information for millions of taxa~\cite{HinchliffEtAl2015}.
Second, a set of~$k$ taxa maximizing phylogenetic diversity can be found on a tree using a greedy algorithm~\cite{PardiGoldman2005,Steel2005}.
Consequently, even very large instances of the basic optimization problem can be solved efficiently~\cite{MinhEtAl2006}.

Evolution, however, is frequently not tree-like.
Reticulate evolutionary processes such as hybridization~\cite{Mallet2007}, horizontal gene transfer~\cite{SoucyEtAl2015}, and recombination~\cite{SchierupHein2000} cause lineages to merge and thus cannot be represented faithfully by a tree~\cite{HusonScornavacca2011}.
Rooted phylogenetic networks generalize phylogenetic trees by allowing vertices with several incoming arcs, called \emph{reticulations}, and can therefore explicitly represent such processes~\cite{huson2010phylogenetic,HusonScornavacca2011}.

Generalizing phylogenetic diversity from trees to networks is not unique, and several definitions have been proposed~\cite{bordewichNetworks,AVGTree}.
Maximum all-paths phylogenetic diversity counts every arc lying on a path from the root to a selected taxon.
Network phylogenetic diversity additionally uses inheritance probabilities to model the probability that an evolutionary feature is transmitted through a reticulation.
Switching-tree measures, which includes minimum-, average-, and maximum-tree PD, instead retain one incoming arc at every reticulation and evaluate ordinary phylogenetic diversity in the resulting tree.
(These measures are defined more formally in the next section.)

The computational simplicity of phylogenetic diversity on trees does not propagate to these extensions.
Optimizing several network-based measures is \NP-hard~\cite{bordewichNetworks,JonesSchestag2023,MaxNPD}, and even evaluating the minimum- and average-switching-tree diversity of a prescribed taxon set cannot be done in polynomial time under common complexity assumptions~\cite{bordewichNetworks,AVGTree}.

Practical conservation planning introduces another constraint: preserving different taxa may require different amounts of resources.
The resulting budgeted problem assigns a cost to each taxon and asks for a set of total cost at most~$B$ that maximizes its phylogenetic diversity.
As a generalization of the \KP problem, optimizing PD under budget constraints is weakly \NP-hard and was previously studied on phylogenetic trees~\cite{BordewichSemple2012,PardiGoldman2007}.
More recently, Holtgrefe and Schestag implemented algorithms for budgeted versions of several network-based diversity measures parameterized by the budget plus the node scanwidth of the network, a measure of its proximity to a tree~\cite{HoltgrefeSchestag2026}.
Their results raise the question of whether this additional structural parameter is fundamentally necessary or whether the budget alone already suffices.

\subsection*{Our contribution.}
We systematically study the computational complexity of evaluating and optimizing the five rooted phylogenetic-diversity measures mentioned above.
For evaluation, the natural parameter is the size~$|A|$ of the prescribed taxon set.
For optimization, we investigate the budget~$B$, which coincides with the solution-size bound in the unit-cost setting.
For every problem considered, we determine whether it is fixed-parameter tractable for the respective parameter or not.
Every problem at least belongs to~\XP.

We also establish substantially stronger classical hardness results for the switching-tree measures.
Minimum- and average-tree phylogenetic diversity are $\Sigma_2^p$-hard, even in a unit-cost setting.
Consequently, neither problem belongs to~\NP unless the polynomial hierarchy collapses.
A summary of the resulting complexity landscape is given in \Cref{tab:complexity-summary}.

\begin{table*}[t]
	\centering
	\small
	\setlength{\tabcolsep}{4pt}
	\begin{tabularx}{\textwidth}{@{}lYYY@{}}
		\toprule
		\textbf{Problem}
		&
		\textbf{Evaluation}
		&
		\multicolumn{2}{c}{\textbf{Optimization}}
		\\
		\cmidrule(lr){3-4}
		\textbf{Parameter}
		&
		\textbf{$|A|$ for a fixed set~$A$}
		&
		\textbf{Budget~$B$ / Solution Size}
		&
		\textbf{classical complexity}
		\\
		\midrule
		\bMAPPD
		&
		\cellcolor{resultgreen}in $\P$
		&
		\cellcolor{resultorange}$\Wh{2}$-hard~\cite{JonesSchestag2023}; in $\XP$
		&
		$\NP$-complete~\cite{bordewichNetworks}
		\\
		\bNetPD
		&
		\cellcolor{resultgreen}in $\P$
		&
		\cellcolor{resultorange}$\Wh{2}$-hard~\cite{JonesSchestag2023}; in $\XP$
		&
		$\NP$-complete~\cite{bordewichNetworks,MaxNPD}
		\\
		\bMaxTreePD
		&
		\cellcolor{resultgreen}in $\P$~\cite{bordewichNetworks}
		&
		\cellcolor{resultyellow}$\FPT$ in~$B$~\Cref{thm:max-tree-fpt}
		&
		$\NP$-complete~\cite{bordewichNetworks,PardiGoldman2007}
		\\
		\bMinTreePD
		&
		\cellcolor{resultyellow}$\FPT$~\Cref{thm:min-tree-evaluation-fpt}
		&
		\cellcolor{resultorange}$\Wh{1}$-hard~\Cref{thm:min-tree-w1-hard};\hspace{2 cm}in $\XP$~\Cref{thm:min-tree-budget-xp}
		&
		$\Sigma_2^p$-complete~\Cref{thm:min-avg-tree-sigma-two-hard}
		\\
		\bAvgTreePD
		&
		\cellcolor{resultorange}$\#\Wh{1}$-hard~\Cref{thm:avg-tree-evaluation-sharp-w1-hard};\hspace{2 cm}in $\XP$~\Cref{prop:average-tree-evaluation-xp}
		&
		\cellcolor{resultorange}$\Wh{1}$-hard~\Cref{thm:min-tree-w1-hard};\hspace{2 cm}in $\XP$~\Cref{thm:avg-tree-budget-xp}
		&
		$\Sigma_2^p$-hard~\Cref{thm:min-avg-tree-sigma-two-hard}
		\\
		\bottomrule
	\end{tabularx}
	\caption{Complexity of evaluating and optimizing the five most popular notions of phylogenetic diversity.
		All positive results for optimization hold for the budgeted versions while hardness results hold for the smaller solution size.
		All optimization versions are \NP-hard and evaluating minimum- and average-tree PD is presumably not in P~\cite{bordewichNetworks,AVGTree}.
		All shown results are for positive taxon costs.
		\bMinTreePD is \NP-hard and \bAvgTreePD is \#P-hard even for~$B=0$ if taxa may have cost~0.  
		}
	\label{tab:complexity-summary}
\end{table*}

While much of our analysis focuses on hardness results, two positive results are particularly notable in light of the algorithms of Holtgrefe and Schestag~\cite{HoltgrefeSchestag2026}.
We show that maximum-tree phylogenetic diversity is already fixed-parameter tractable in the budget alone, making the additional parameter node scanwidth theoretically redundant.
It may nevertheless remain valuable for obtaining practically efficient running times.
Further, minimum-tree diversity can be evaluated in fixed-parameter time with respect to the size of the prescribed set, a parameter that is incomparable with node scanwidth.

\subsection*{Related work.}
The problem of selecting a small but diverse subset occurs in many fields: conservation planning, facility location, information retrieval, data summarization, and portfolio selection, to name a few.
We only present related work in maximization of phylogenetic diversity of networks here%
\ifAppendix
~and present further related work in Appendix~\ref{adx:related-work}.
\else
.
Further related work is in the paper's ArXiv version.
\fi

The extensions of phylogenetic diversity that have been proposed for phylogenetic networks differ in whether diversity is measured using all root-to-taxon paths, a suitable subnetwork, or some value derived from switching trees~\cite{bordewichNetworks}.
The classical complexity of optimizing several of these measures was studied by Bordewich, Semple, and Wicke~\cite{bordewichNetworks}, while Jones and Schestag initiated their parameterized analysis~\cite{JonesSchestag2023}.
While most of these measures are \NP-hard, they are \FPT in the number of reticulations~\cite{JonesSchestag2023,AVGTree,MaxNPD}.
It is further known that average-tree~PD can be computed in linear time on reticulation-visible networks~\cite{AVGTree2} and that network~PD can be maximized with a greedy algorithm on ultrametric level-1 networks~\cite{schestag2027ultrametric}.
The PhyloZoo package~\cite{Holtgrefe2026PhyloZoo} contains algorithms for most of these measures~\cite{HoltgrefeSchestag2026,PaNDA}.

\toappendix{
\section{Further Related Work}
\label{adx:related-work}

\subparagraph*{Comparison to Submodular Maximization.}
Two common algorithmic interpretations of diversity are coverage and dispersion.
Coverage objectives reward the representation of distinct features, whereas dispersion objectives reward large distances between selected objects.
In \textsc{Budgeted Maximum Coverage}, we are given a universe of elements, each with a nonnegative weight, a family of subsets of this universe, a nonnegative cost for every set, and a budget.
The objective is to select sets of total cost at most the budget such that the total weight of the elements in their union is maximized.
The problem admits a tight $(1-1/e)$-approximation~\cite{KhullerEtAl1999}.
More generally, the same approximation guarantee holds for maximizing an arbitrary nonnegative monotone submodular function subject to a knapsack constraint~\cite{Sviridenko2004}.
Distance-based diversity is commonly expressed by maximizing either the minimum distance or the sum of pairwise distances among the selected objects~\cite{RaviEtAl1994}.

Rooted phylogenetic diversity belongs naturally to the coverage-based view.
Every arc of a rooted phylogenetic tree can be regarded as a feature whose weight is gained whenever at least one descendant taxon is selected.
Phylogenetic diversity on trees is a monotone submodular function mapping a set of taxa to a diversity score.
It has the additional property that its feature sets form a laminar family.
This additional structure explains why selecting a fixed number of taxa of maximum phylogenetic diversity can be solved exactly by a greedy algorithm~\cite{PardiGoldman2005,Steel2005}, whereas greedy algorithms provide only an approximation for general coverage or submodular objectives.
When taxa have nonuniform costs, the resulting budgeted problem becomes a generalization of \KP and as such \NP-hard, but admits a pseudo-polynomial dynamic-programming algorithm~\cite{PardiGoldman2007}.

There is also a useful distinction between the measures from the viewpoint of submodular optimization.
Average-tree phylogenetic diversity is a nonnegative linear combination of tree-based phylogenetic-diversity functions and is therefore monotone and submodular.
Nevertheless, general submodular-maximization algorithms assume efficient access to the objective value, whereas evaluating average-tree phylogenetic diversity can itself be computationally hard.
Moreover, taking the minimum or maximum over switching trees does not generally preserve submodularity.
Consequently, neither the exact parameterized complexity nor the evaluation complexity of the measures studied here follows from the general theory of budgeted submodular maximization.

\subparagraph*{Conservation under uncertainty.}
The allocation of limited conservation resources was formalized more generally in the Noah's Ark problem~\cite{Weitzman1998}.
In its phylogenetic formulation, every taxon has a survival probability that can be increased through conservation spending, and the objective is to maximize expected future phylogenetic diversity.
Hartmann and Steel identified special cases that remain solvable by a greedy algorithm~\cite{HartmannSteel2006}, while Pardi and Goldman gave a dynamic-programming approach that also applies to several variants with taxon-specific extinction risks~\cite{PardiGoldman2007}.
The Generalized Noah's Ark Problem allows several conservation projects with different costs and effects for each taxon and has been studied using parameterized complexity analysis~\cite{KomusiewiczSchestag2026}.

\subparagraph*{Considering ecological constraints.}
Other extensions change which collections of taxa may be selected.
In the \textsc{Nature Reserve Selection Problem}, the objects selected under the budget are geographic regions, each of which protects several taxa, and the objective is the phylogenetic diversity of their union~\cite{BordewichSemple2008,MoultonEtAl2007}.
Related work has incorporated the possible loss of biological features and more general split systems~\cite{BordewichSemple2012}.

The study of PD under ecological dependencies considers the case that not just any set of taxa can be preserved while any other set may go extinct.
In this, PD is only optimized among all viable sets, for example by requiring that every preserved predator has at least one preserved prey.
Thus, ecological-dependency models and the present work address complementary complications: the former restrict which taxa can meaningfully be preserved together, while the latter changes how their shared evolutionary history is evaluated.
Such constraints were studied on phylogenetic trees~\cite{FallerEtAl2011,MoultonEtAl2007,spillner} and on phylogenetic networks~\cite{JonesSchestag2025}.
It has been studied intensively for which structural parameters of the food web \FPT-algorithms can be obtained~\cite{1PDDkernel,KomusiewiczSchestag2024,WeightedFW}.
} 

\section{Preliminaries}
\label{sec:prelims}

\subsection{Basic notation and phylogenetic networks}
\label{subsec:prelim-networks}

We write $\mathbb{N}_0:=\{0,1,2,\ldots\}$, $[k]:=\{1,\ldots,k\}$, and $[k]_0:=\{0,\ldots,k\}$.
The notation $\Oh^*$ suppresses factors polynomial in the total input size.

All graphs considered in this paper are finite and have no parallel arcs or edges.
Directed graphs have arcs and undirected graphs have edges.
For a directed graph $G=(V,E)$ and a vertex $v\in V$, let $E_v^-:=\{uv\in E\}$ and $E_v^+:=\{vu\in E\}$ denote the sets of incoming and outgoing arcs of~$v$, respectively.
For vertices $u,v\in V$, we call $u$ an ancestor of~$v$ if there is a directed path from~$u$ to~$v$.
For a vertex $v\in V$, let $\anc[v]$ denote the set containing~$v$ and all its ancestors.

A \emph{rooted phylogenetic network} on a finite taxon set~$X$ is a directed acyclic graph $\Net=(V,E)$ with a single root~$\rho$ such that the leaves are bijectively labeled by the elements of~$X$.
We interchangeably write taxa and leaves.
The \emph{root~$\rho$} has indegree~0 and outdegree at least~2.
Every \emph{leaf} has indegree~1 and outdegree~0.
Every remaining vertex is either a \emph{tree-vertex} (indegree~1 and outdegree at least~2) or a \emph{reticulation} (indegree at least~2 and outdegree~1).
We write $R(\Net)$ for the set of reticulations of~$\Net$.
A rooted phylogenetic network is binary if the root and every tree-vertex have outdegree~2 and every reticulation has indegree~2.
We do not necessarily consider binary networks in this work, but indicate how reductions can be transformed to work for binary networks.

Unless stated otherwise, every arc $e\in E$ has a nonnegative rational weight~$\w(e)$.
For an arc set $E'\subseteq E$, define~$\w(E'):=\sum_{e\in E'}\w(e)$.
For a subgraph $G$ of~$\Net$, we abbreviate $\w(G):=\w(E(G))$.

\subsection{Phylogenetic diversity}
\label{subsec:prelim-network-pd}

A rooted phylogenetic tree is a rooted phylogenetic network without reticulations.
More generally, if $T$ is any rooted tree and $A\subseteq X$, let $T[A]$ be the union of the unique paths in~$T$ from its root to the vertices in~$A$.
The phylogenetic diversity of~$A$ in~$T$ is
\begin{equation}
	\label{eq:tree-pd}
	\PDsub{T}(A):=\w\bigl(T[A]\bigr).
\end{equation}
So, this is the total weight of arcs on path from the root to vertices in~$A$.

Several extensions of phylogenetic diversity from trees to networks have been proposed.

\paragraph*{All-paths PD.}
For $A\subseteq X$, let $\Net[A]$ be the subgraph consisting of all vertices and arcs that lie on a directed path from~$\rho$ to a taxon in~$A$.
The maximum all-paths diversity of~$A$ is
\begin{equation}
	\label{eq:map-pd-definition}
	\MapPD(A):=\w\bigl(\Net[A]\bigr).
\end{equation}
Thus, an arc contributes if it lies on at least one root-to-$A$ path.

\paragraph*{Network-PD.}
For Network-PD, every arc entering a reticulation is assigned an inheritance proportion $p(e)\in[0,1]\cap\mathbb{Q}$.
These inheritance proportions are not required to sum to~1 at a reticulation.
For an arc $uv\in E$ and a taxon set $A\subseteq X$, define $\gamma_A^p(uv)$ recursively as follows.
If $v$ is a leaf contained in~$A$, then $\gamma_A^p(uv) = 1$.
If $v$ is a leaf not contained in~$A$, then $\gamma_A^p(uv) = 0$.
If $v$ is a reticulation with outgoing arc~$vw$, then $\gamma_A^p(uv) = p(uv)\gamma_A^p(vw)$.
Finally, if $v$ is a tree-vertex, then $\gamma_A^p(uv) = 1-\prod_{vw\in E_v^+}\bigl(1-\gamma_A^p(vw)\bigr)$.
The Network-PD of~$A$ is
\begin{equation}
	\label{eq:network-pd-definition}
	\NetPD(A)
	:=
	\sum_{e\in E}\w(e)\gamma_A^p(e).
\end{equation}
If every inheritance proportion equals one, then Network-PD equals all-paths PD.

\paragraph*{Switching trees.}
A switching~$\sigma$ of a network~$\Net$ chooses exactly one incoming arc $\sigma(v)\in E_v^-$ for every reticulation $v\in R(\Net)$.
Let $\mathcal{S}(\Net)$ denote the set of all switchings of~$\Net$.
The switching tree $T_\sigma$ is obtained from~$\Net$ by removing all incoming arcs at reticulations~$v$ except for $\sigma(v)$.
The resulting rooted tree may contain leaves not in~$X$ or vertices of indegree~1 and outdegree~1, which do not affect its phylogenetic-diversity values.

The maximum- and minimum-tree PD of $A$ are
\begin{align}
	\label{eq:max-tree-pd}
	\MaxPD(A)
	:=
	&\max_{\sigma\in\mathcal{S}(\Net)}\PDsub{T_\sigma}(A)
	\qquad\text{and}\\
	\label{eq:min-tree-pd}
	\MinPD(A)
	:=
	&\min_{\sigma\in\mathcal{S}(\Net)}\PDsub{T_\sigma}(A).
\end{align}

\paragraph*{Average-tree diversity.}
For average-tree diversity, every arc incoming at a reticulation is assigned an inheritance probability $\lambda(e)\in[0,1]\cap\mathbb{Q}$ such that~$\sum_{e\in E_v^-}\lambda(e)=1$ for every reticulation $v\in R(\Net)$.
The choices at distinct reticulations are independent.
The probability of a switching $\sigma\in\mathcal{S}(\Net)$ is therefore~$P_\lambda(\sigma) := \prod_{v\in R(\Net)}\lambda\bigl(\sigma(v)\bigr)$.
These probabilities satisfy $\sum_{\sigma\in\mathcal{S}(\Net)}P_\lambda(\sigma)=1$.

For any taxon set $A\subseteq X$, the average-tree phylogenetic diversity of~$A$ is
\begin{equation}
	\label{eq:average-tree-pd-definition}
	\AvgPDsub{\Net}(A)
	:=
	\sum_{\sigma\in\mathcal{S}(\Net)}
	P_\lambda(\sigma)\PDsub{T_\sigma}(A).
\end{equation}
This is the expected phylogenetic diversity of~$A$ in a switching tree drawn according to the inheritance probabilities.
For algorithmic purposes, we later use an extension to arbitrary vertex sets~$A \subseteq V(\Net)$.

If $\Net$ is a tree, then each of the five measures defined above equals the ordinary phylogenetic diversity in~$\Net$.
Furthermore, all five measures are monotone with respect to the selected taxon set when the arc weights are nonnegative.

\subsection{Problem Definitions}
\label{subsec:prelim-problems}

Each taxon is assigned a cost function $c\colon X\to\mathbb{N}_0$.
We generalize this to subsets~$A \subseteq X$ of taxa by~$c(A):=\sum_{x\in A}c(x)$.
Some results only hold for positive costs.
These are clearly marked.

For the phylogenetic diversity measures $\mathrm{PD} \in \{\MapPD, \NetPD, \MinPD, \MaxPD, \AvgPD\}$, we consider the following evaluation and optimization problems.

\problemdef{Evaluate $\mathrm{PD}$}
{A phylogenetic network~\Net and a set~$A \subseteq X$.}
{Compute~$\mathrm{PD}(A)$.}

\problemdef{Optimize $\mathrm{PD}$}
{A phylogenetic network~\Net, costs~$c$, budget~$B$.}
{Find a set~$A \subseteq X$ maximizing~$\mathrm{PD}(A)$ subject to~$c(A) \leq B$.}

When we show hardness, we add a threshold parameter~$D$ and ask whether~$\mathrm{PD}(A) \geq D$ or whether such a set~$A$ exists.
Even in these cases, we say that it is the evaluation or optimization problem.
We abbreviate the problems as \bMAPPD, \bNetPD, \bMaxTreePD, \bMinTreePD, and \bAvgTreePD, respectively.

\subsection{Parameterized and classical complexity}
\label{subsec:prelim-complexity}

A \emph{parameterized problem} consists of an input instance~$I$ together with an integer parameter~$k$.
It is \emph{fixed-parameter tractable} with respect to~$k$ if it can be solved in time $f(k)\cdot |I|^{\mathcal{O}(1)}$ for some computable function~$f$.
It belongs to $\XP$ if it can be solved in time $|I|^{f(k)}$ for some computable function~$f$.
A $\Wh{i}$-hard problem is expected not to be fixed-parameter tractable.

The class $\NP$ consists of decision problems whose yes-instances admit polynomially verifiable certificates.
The class $\Sigma_2^p$ consists of decision problems expressible in the form~$I\in L \quad\Longleftrightarrow\quad \exists y\ \forall z\colon R(I,y,z)$, where the lengths of $y$ and~$z$ are polynomially bounded in $|I|$ and the predicate~$R$ is decidable in polynomial time.

\section{Evaluating Phylogenetic Diversity}
\label{sec:eval}
For a given set of taxa~$A$, the diversity score of~$A$ can be computed in polynomial time for most measures, however not for minimum- and average-tree-PD~\cite{bordewichNetworks,AVGTree}.
In this section, we consider parameterizing these two problems by the size of the evaluated set.
Since checking whether~$A$ has total cost~$B$ is trivial, we generally ignore costs here.

\paragraph*{Evaluating Min-Tree-PD is FPT.}
Computing $\MinPD(A)$ is \NP-hard in general~\cite{bordewichNetworks}.
We start by observing that $\MinPD(A)$ can be computed in \FPT-time with respect to~$|A|$.

\begin{theorem}
	\label{thm:min-tree-evaluation-fpt}
	Let $\Net=(V,E,\omega)$ be a phylogenetic network rooted at $\rho$ with nonnegative arc weights, and let $A\subseteq X$.
	Then $\MinPD(A)$ can be computed in~$\Oh\bigl(3^{|A|} \cdot |V| + 2^{|A|} \cdot |E|\bigr)$ time.
\end{theorem}

We first observe that evaluating $\MinPD(A)$ is equivalent to computing a minimum-weight directed Steiner tree in $\Net$ with root~$\rho$ and terminal set~$A$.
We then apply the classic dynamic programming algorithm of Dreyfus and Wagner for the undirected version of \textsc{Steiner Tree}~\cite{DreyfusWagner1971}, whose applicability to \textsc{Steiner Tree on DAGs} is noted by Jones, Lokshtanov, Ramanujan, Saurabh, and Such{\'y}~\cite{JonesEtAl2017}.
Recall that in \textsc{Steiner Tree}, we are given an edge-weighted undirected graph~$G$ and a set~$A \subseteq V(G)$ of terminals, and seek a minimum-weight connected subgraph of~$G$ containing all terminals~$A$.
In \textsc{Steiner Tree on DAGs}, $G$ is directed and we are additionally given a root~$r \in V(G)$.
Here, the solution must contain a directed path from the root to any terminal.
Since $\Net$ is acyclic, we slightly change the algorithm and implement the directed shortest-path relaxations by processing the vertices bottom-up.

\begin{proof}
	\proofpara{Connection to Steiner Tree on DAGs}
	Consider a \textsc{Steiner Tree on DAGs} instance whose digraph is $\Net$ with root $\rho$ and arc weights given by $\w$, and with terminal set $A \subseteq X$.
	For every switching $\sigma$, the union of the root-to-$A$ paths in $T_{\sigma}$ is a feasible directed Steiner tree of weight $\PDsub{T_{\sigma}}(A)$.
	Consequently, the optimum directed Steiner-tree value is at most $\MinPD(A)$.
	
	Conversely, let $H$ be a feasible directed Steiner subgraph connecting $\rho$ to every taxon in $A$.
	Because every vertex of $H$ is reachable from $\rho$, we may retain one incoming arc for every nonroot vertex of $H$ so that all retained vertices remain reachable from $\rho$.
	We may then discard every arc and vertex that does not lie on a path from $\rho$ to a taxon in $A$.
	The resulting subgraph is an out-tree connecting $\rho$ to $A$, and its weight is at most the weight of $H$ because all arc weights are nonnegative.
	It contains at most one incoming arc of every reticulation and can therefore be extended to a switching of $\Net$ by choosing arbitrary incoming arcs at unused reticulations.
	The root-to-$A$ part of this switching has weight at most the weight of $H$.
	Consequently, $\MinPD(A)$ is at most the optimum directed Steiner tree value.
	Hence, the two values equal.
	\ifAppendix
	
	For self-containment, we present the \FPT-algorithm for \textsc{Steiner Tree on DAGs} in \Cref{prop:directed-steiner-tree} in the appendix.
	\fi
\end{proof}

\toappendix{
\section{Steiner Tree on DAGs is FPT}
We apply the classic dynamic programming algorithm of Dreyfus and Wagner for the undirected version of \textsc{Steiner Tree}~\cite{DreyfusWagner1971}, whose applicability to acyclic graphs is noted by Jones, Lokshtanov, Ramanujan, Saurabh, and Such{\'y}~\cite{JonesEtAl2017}.
\begin{proposition}
	\label{prop:directed-steiner-tree}
	\textsc{Steiner Tree} on a directed acyclic graph~$G = (V,E)$ with terminals~$A$ can be solved in $\Oh\bigl(3^{|A|} \cdot |V| + 2^{|A|} \cdot |E|\bigr)$ time.
\end{proposition}
\begin{proof}
	\proofpara{Solving Steiner Tree on DAGs}
	For self-containment, we adapt the algorithm of Dreyfus and Wagner~\cite{DreyfusWagner1971} to \textsc{Steiner Tree on DAGs}.
	Let~$\w$ be the nonnegative weight function and let~$S^*$ be the set of sources.
	We add~$\rho$ as the global source and a 0-weight arc to each vertex in~$S$.
	Let $A$ be the set of terminals.
	We may assume that $A$ is the set of sinks of the DAG, because we can remove all sinks that are not terminals and for every terminal~$q$ that is not a sink we can add a leaf-neighbor~$q^*$ and replace~$q$ with~$q^*$ in~$A$.
	Both tables introduced below have one entry for every vertex $v\in V$ and every nonempty subset $S\subseteq A$.
	For every $v\in V$ and every nonempty $S\subseteq A$, let $D[v,S]$ be the minimum weight of an out-tree rooted at~$v$ that contains a directed path from~$v$ to every taxon in~$S$.
	We set $D[v,S]:=\infty$ if no such out-tree exists.
	We use an auxiliary table~$M[v,\cdot]$ to describe solutions that either consider a singleton terminal as their root~$v$ or where two proper subsets of terminals are in different branches at their root~$v$.
	
	We process the nonempty subsets~$S\subseteq A$ in increasing order of their cardinality.
	After computing $M[v,S]$ for every $v\in V$, we compute the entries $D[v,S]$ by scanning the directed acyclic graph bottom-up.
	For every $v\in V$, set
	\begin{align}
		\label{eqn:def-D}
		D[v,S]
		:=
		\min\left\{
		M[v,S],
		\min_{vw \in E}\bigl(\omega(vw)+D[w,S]\bigr)
		\right\}.
	\end{align}
	When processing~$v$, the value $D[w,S]$ is already available because~$w$ is a child of~$v$.
	
	It remains to show how to compute entries of~$M$.
	For every $v\in V$ and every singleton $\{x\}\subseteq A$, define~$M[v,\{x\}] := 0$ if $v=x$ and $M[v,\{x\}] := \infty$ if $v \neq x$.
	For every $v\in V$ and every $S\subseteq A$ with $|S|\geq 2$, define~$M[v,S] := \min_{\emptyset\neq S'\subsetneq S} \bigl(D[v,S']+D[v,S\setminus S']\bigr)$.
	All entries on the right-hand side have already been computed because both $S'$ and $S\setminus S'$ are proper subsets of~$S$.
	
	The weight of a minimum-weight Steiner subgraph is stored in~$D[\rho,A]$.
	
	\proofpara{Correctness}
	We prove that if $Q$ is a directed Steiner subgraph rooted at~$v$ that contains terminals~$S \subseteq A$, then $D[v,S]$ is at most the weight of $Q$. Afterward, we show that if $D[v,S] = d$, then there is a directed Steiner subgraph~$Q$ rooted at~$v$ that contains terminals~$S \subseteq A$ and has a weight of~$d$.
	
	We first prove that, for every directed Steiner subgraph~$Q$ rooted at a vertex~$v$ and reaching every terminal in a nonempty set~$S\subseteq A$, we have~$D[v,S]\leq \omega(Q)$.
	Since all arc weights are nonnegative, the subgraph~$Q$ contains an out-tree~$T$ rooted at~$v$ that reaches every terminal in~$S$ and satisfies $\omega(T)\leq\omega(Q)$.
	Indeed, we may choose one incoming arc for every vertex of~$Q$ other than~$v$ and then remove every arc that does not lie on a path from~$v$ to a terminal in~$S$.
	It therefore suffices to prove $D[v,S]\leq\omega(T)$.
	We prove this statement by induction on the number of arcs of~$T$.
	
	If $T$ has no arc, then $S=\{v\}$.
	Consequently, $M[v,S]=0$ and hence $D[v,S]=0\leq\omega(T)$.
	
	Now suppose that $T$ contains at least one arc.
	Assume first that~$v$ has exactly one child~$w$ in~$T$.
	Since all terminals are leaves, $v\notin S$.
	Removing~$v$ and the arc~$vw$ from~$T$ yields an out-tree~$T'$ rooted at~$w$ that reaches every terminal in~$S$.
	By the induction hypothesis, $D[w,S]\leq\omega(T')$.
	The second alternative in the recurrence for $D[v,S]$ therefore gives~$D[v,S] \leq \omega(vw)+D[w,S] \leq \omega(vw)+\omega(T') = \omega(T)$.
	
	Assume next that~$v$ has at least two children in~$T$.
	Since all arcs not leading to a terminal of~$S$ have been removed, the subtree below each child of~$v$ contains at least one terminal of~$S$.
	Partition the children of~$v$ into two nonempty groups, and let~$S'$ be the set of terminals reached through the first group.
	The two groups induce out-trees~$T_1$ and~$T_2$ rooted at~$v$ that reach $S'$ and $S\setminus S'$, respectively.
	Both trees have fewer arcs than~$T$, and their arc sets are disjoint.
	The induction hypothesis gives~$D[v,S']\leq\omega(T_1)$ and~$D[v,S\setminus S']\leq\omega(T_2)$.
	Consequently, $D[v,S] \leq M[v,S] \leq D[v,S']+D[v,S\setminus S'] \leq \omega(T_1)+\omega(T_2) = \omega(T)$.
	This proves the first direction.
	
	For the converse direction, we now prove that, whenever $D[v,S]=d<\infty$, there is a directed Steiner subgraph~$Q$ rooted at~$v$ that reaches every terminal in~$S$ and has weight exactly~$d$.
	We proceed by induction over the order in which the entries of~$D$ are computed, namely first by increasing cardinality of~$S$ and then according to the bottom-up ordering of the vertices.
	
	Suppose first that $D[v,S]=M[v,S]$, the first case in~\Cref{eqn:def-D}.
	If $|S|=1$, then, because~$d$ is finite, $S=\{v\}$ and $d=0$.
	The subgraph consisting only of~$v$ is therefore a suitable directed Steiner subgraph.
	Now suppose that $|S|\geq 2$.
	There is a nonempty proper subset $S'\subsetneq S$ such that~$d = D[v,S']+D[v,S\setminus S']$.
	By the induction hypothesis, there are directed Steiner subgraphs $Q_1$ and~$Q_2$, both rooted at~$v$, of weights $D[v,S']$ and $D[v,S\setminus S']$ that reach $S'$ and $S\setminus S'$, respectively.
	Their union~$Q:=Q_1\cup Q_2$ is a directed Steiner subgraph rooted at~$v$ that reaches every terminal in~$S$.
	We get~$\omega(Q) \leq \omega(Q_1)+\omega(Q_2) = d$.
	The equality follows because~$d = D[v,S] \leq \omega(Q)$ with the first direction of the correctness proof.
	
	It remains to consider the second case in~\Cref{eqn:def-D} which is~$D[v,S] = \omega(vw)+D[w,S]$ for some arc~$vw\in E$.
	The entry $D[w,S]$ was computed before $D[v,S]$ in the bottom-up scan.
	By the induction hypothesis, there is a directed Steiner subgraph~$Q'$ rooted at~$w$ that reaches every terminal in~$S$ and has weight $D[w,S]$.
	Adding the arc~$vw$ produces a directed Steiner subgraph~$Q$ rooted at~$v$ that reaches every terminal in~$S$.
	Since the network is acyclic, $Q'$ cannot contain~$v$ and hence cannot contain the arc~$vw$.
	Therefore, $\omega(Q) = \omega(vw)+\omega(Q') = \omega(vw)+D[w,S] = d$.
	This proves the second direction and hence the correctness of the dynamic program.
	
	\proofpara{Running time}
	For each vertex~$v$, computing all entries~$M[v,\cdot]$ takes~$\Oh\left(\sum_{S\subseteq A}2^{|S|}\right) = \Oh(3^{|A|})$ time.
	Hence, all entries of~$M$ can be computed in $\Oh(3^{|A|} |V|)$ time.
	For each nonempty subset~$S\subseteq A$, the bottom-up scan takes $\Oh(|V|+|E|)$ time.
	Thus, all entries of~$D$ can be computed in~$\Oh\bigl(3^{|A|} \cdot |V| + 2^{|A|} \cdot |E|\bigr)$ time.
\end{proof}
}

\paragraph*{Evaluating Average-Tree-PD is \#\Wh{1}-hard and in~\XP.}
Computing $\AvgPD(A)$ is $\#\mathrm{P}$-hard when the size of $A$ is unrestricted~\cite{AVGTree}.
In the following, we show that this evaluation is \XP with respect to $|A|$, but is unlikely to be fixed-parameter tractable.

\begin{proposition}
	\label{prop:average-tree-evaluation-xp}
	On a rooted phylogenetic network $\Net=(V,E,\omega)$ with rational inheritance probabilities, $\AvgPD(A)$ for a set $A\subseteq X$ can be computed using~$\Oh\bigl(Z^{|A|} \cdot |A| \cdot \Delta^{-}\bigr)$ rational arithmetic operations, where $Z \leq |V|-|X|+1$ is the maximum number of ancestors of any taxon and $\Delta^{-}$ is the maximum indegree.
\end{proposition}

\begin{proof}
	If $A$ is empty, then $\AvgPD(A)=0$.
	So assume that $A$ is nonempty.
	
	We extend the definition of average-tree PD to sets of arbitrary vertices~$U \subseteq V$.
	Let~$\sigma$ be a random switching of~$\Net$.
	For a set~$U\subseteq V$, let $T_\sigma[U]$ be the union of the paths from~$\rho$ to the vertices in~$U$ in the switching tree~$T_\sigma$.
	We define~$\AvgPD(U) := \sum_{\text{switchings } \sigma} P_\lambda(\sigma) \cdot \w(T_\sigma[U])$.
	This agrees with the usual definition when $U\subseteq X$.
	
	\proofpara{Algorithm}
	Fix a topological ordering~$\tau$ of~$\Net$ such that $\tau(u)<\tau(v)$ for every arc~$uv\in E$.
	For every non-root vertex~$v$, the inheritance probabilities of its incoming arcs define a probability distribution.
	Recall that $\lambda(uv)\in[0,1]$ denotes the inheritance probability of an arc~$uv$.
	If~$v$ is not a reticulation, then its unique incoming arc has inheritance probability~1.
	
	We trace the ancestral lineages of the taxa in~$A$ toward the root.
	A state is an $|A|$-tuple~$\mathbf{v}=(v_1,\ldots,v_{|A|})$ of vertices.
	The entry~$v_i$ has a path to~$x_i$ and thus represents the current position of the lineage ending at~$x_i$.
	Different entries may be equal, in which case the corresponding lineages have joined (coalesced in biological terms) and must subsequently make the same choices.
	Define~$U(\mathbf{v}) := \{v_1,\ldots,v_{|A|}\}$.
	We use table $F[\mathbf{v}]$ which is intended to store $\AvgPD(U(\mathbf{v}))$.
	
	As the base case, set~$F[(\rho,\ldots,\rho)] := 0$.
	Now consider any other state~$\mathbf{v}$.
	Let~$v$ be the vertex of maximum topological index occurring in~$\mathbf{v}$.
	This vertex is unique, although it may occur in several coordinates.
	For every incoming arc~$uv\in E$, let $\mathbf{v}^{uv}$ be obtained from~$\mathbf{v}$ by replacing every occurrence of~$v$ by~$u$.
	We set
	$$
	F[\mathbf{v}]
	:=
	\sum_{uv\in E_v^-}
	\lambda(uv)
	\bigl( \omega(uv)+F(\mathbf{v}^{uv}) \bigr).
	$$
	Every entry of $\mathbf{v}^{uv}$ remains an ancestor of its corresponding taxon, so $\mathbf{v}^{uv}$ is a valid state.
	
	Finally, we return~$F[(x_1,\ldots,x_{|A|})]$.
	
	\proofpara{Correctness}
	We prove that~$F[\mathbf{v}] = \AvgPD(U(\mathbf{v}))$ for every state~$\mathbf{v}$.
	We proceed by induction on $\sum_{i=1}^{{|A|}} \tau(v_i)$.
	
	If $\mathbf{v}=(\rho,\ldots,\rho)$, then $U(\mathbf{v})=\{\rho\}$.
	The union of the paths from~$\rho$ to the vertices in $U(\mathbf{v})$ contains no arc, and hence~$F[\mathbf{v}] = 0 = \AvgPD(U(\mathbf{v}))$.
	
	Now let $\mathbf{v}\neq(\rho,\ldots,\rho)$, and let~$v$ be the vertex of maximum topological index occurring in~$\mathbf{v}$.
	Since~$v$ has maximum topological index, it is not a proper ancestor of any other distinct vertex occurring in~$\mathbf{v}$.
	Consequently, the incoming arc of~$v$ selected by a switching is contained in the rooted subtree connecting $U(\mathbf{v})$ because~$v$ occurs in~$\mathbf{v}$.
	It is counted only once even if~$v$ occurs in several coordinates.
	
	After including the arc~$uv$, all occurrences of~$v$ switch to~$u$.
	The remaining arcs required to connect the current lineage positions to the root are precisely the arcs required for the state~$\mathbf{v}^{uv}$.
	Therefore, $\AvgPD(U(\mathbf{v})) = \sum_{uv\in E_v^-} \lambda(uv) \bigl( \omega(uv)+\AvgPD(U(\mathbf{v}^{uv})) \bigr)$.
	Every occurrence of~$v$ is replaced by its parent~$u$, so~$\sum_{i=1}^{{|A|}}\tau\bigl((\mathbf{v}^{uv})_i\bigr) < \sum_{i=1}^{{|A|}}\tau(v_i)$.
	The induction hypothesis therefore gives~$F(\mathbf{v}^{uv}) = \AvgPD(U(\mathbf{v}^{uv}))$ for every incoming arc~$uv$ of~$v$.
	Substituting these equalities into the recurrence proves~$F[\mathbf{v}] = \AvgPD(U(\mathbf{v}))$.
	Applying this equality to $(x_1,\ldots,x_{|A|})$ proves that the algorithm returns $\AvgPD(A)$.
	
	\proofpara{Running time}
	For every $i\in[{|A|}]$, the coordinate~$v_i$ has at most $Z$ possible values.
	Consequently, the table contains at most~$Z^{|A|}$ entries.
	For each state, finding the vertex of maximum topological index and constructing one successor tuple takes $\Oh(|A|)$ time.
	The selected vertex has at most~$\Delta^-$ incoming arcs, so each state can be processed in $\Oh(|A| \cdot \Delta^-)$ time.
	The total running time is therefore~$\Oh\bigl(Z^{|A|} \cdot |A| \cdot \Delta^{-}\bigr)$.
	Finally, we observe $|\anc[x]|\leq |V|-|X|+1$ for every $x\in X$, as no taxon distinct from~$x$ can be an ancestor of~$x$.
\end{proof}

Next, we show that computing $\AvgPD(A)$ is $\#\Wh{1}$-hard with respect to the size of~$A$.
This is distinct from \Wh{1}-hardness, but as~$\#\Wh{1} \not\subseteq \FPT$ is generally assumed, improving the previous algorithm to an FPT-algorithm seems unlikely.

\begin{theorem}
	\label{thm:avg-tree-evaluation-sharp-w1-hard}
	Computing $\AvgPD(A)$ is $\#\Wh{1}$-hard when parameterized by $|A|$ under fixed-parameter Turing reductions, even if $A$ is the complete taxon set and every arc has weight in~$\{0,1\}$.
\end{theorem}

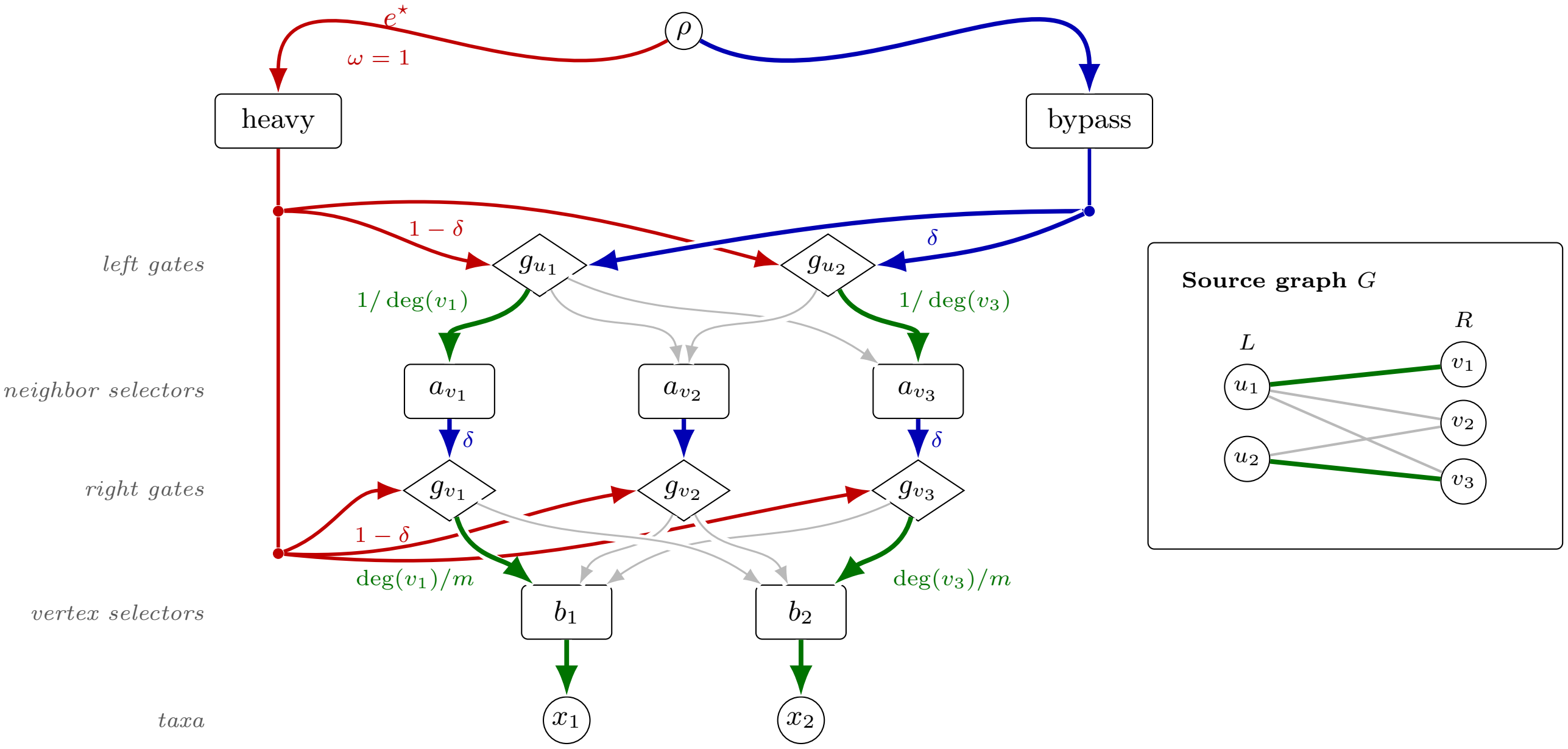
\begin{figure*}[t]
	\centering
	\resizebox{\textwidth}{!}{
		\begin{tikzpicture}[
			x=1cm,
			y=1cm,
			>=Latex,
			font=\small,
			gate/.style={
				diamond,
				draw,
				aspect=1.5,
				inner sep=1.5pt,
				fill=white
			},
			selector/.style={
				draw,
				rounded corners=2pt,
				minimum width=10mm,
				minimum height=6mm,
				fill=white
			},
			taxon/.style={
				draw,
				circle,
				inner sep=1.5pt,
				fill=white
			},
			supply/.style={
				draw,
				rounded corners=2pt,
				minimum width=14mm,
				minimum height=6mm,
				fill=white
			},
			junction/.style={
				circle,
				fill,
				inner sep=1.2pt
			},
			bridge over red/.style={
				preaction={
					draw=white,
					line width=3.4pt,
					-
				}
			},
			ordinary/.style={
				->,
				gray!55,
				line width=0.6pt,
				bridge over red
			},
			selected/.style={
				->,
				green!45!black,
				line width=1.5pt,
				bridge over red
			},
			bypass/.style={
				->,
				blue!70!black,
				line width=1.4pt,
				bridge over red
			},
			bypass rail/.style={
				blue!70!black,
				line width=1.1pt,
				bridge over red
			},
			heavy/.style={
				->,
				red!75!black,
				line width=1.1pt
			},
			heavy rail/.style={
				red!75!black,
				line width=1.1pt
			},
			layer/.style={
				font=\scriptsize\itshape,
				text=black!65,
				anchor=east
			}
			]
			
			\node[taxon] (rho) at (0,8) {$\rho$};
			\node[supply] (heavySupply) at (-4.5,7) {heavy};
			\node[supply] (bypassSupply) at (4.5,7) {bypass};
			
			\draw[heavy]
			(rho)
			to[out=210,in=90]
			node[midway,above left] {$e^\star$}
			node[midway,below left,font=\scriptsize] {$\omega=1$}
			(heavySupply);
			
			\draw[bypass]
			(rho)
			to[out=330,in=90]
			(bypassSupply);
			
			\node[junction,red!75!black] (heavyLeft) at (-4.5,6) {};
			\node[junction,red!75!black] (heavyRight) at (-4.5,2.2) {};
			\node[junction,blue!70!black] (bypassLeft) at (4.5,6) {};
			
			\draw[heavy rail]
			(heavySupply)
			--
			(heavyLeft)
			--
			(heavyRight);
			
			\draw[bypass rail]
			(bypassSupply)
			--
			(bypassLeft);
			
			\node[gate] (gu1) at (-1.6,5.4) {$g_{u_1}$};
			\node[gate] (gu2) at (1.6,5.4) {$g_{u_2}$};
			
			\node[layer] at (-5.2,5.4) {left gates};
			
			\draw[heavy]
			(heavyLeft)
			to[out=0,in=170]
			node[near end,above,font=\scriptsize] {$1-\delta$}
			(gu1.west);
			
			\draw[heavy]
			(heavyLeft)
			to[out=7,in=165]
			(gu2.west);
			
			\draw[bypass]
			(bypassLeft)
			to[out=180,in=10]
			(gu1.east);
			
			\draw[bypass]
			(bypassLeft)
			to[out=205,in=8]
			node[near end,above,font=\scriptsize] {$\delta$}
			(gu2.east);
			
			\node[selector] (av1) at (-2.6,4) {$a_{v_1}$};
			\node[selector] (av2) at (0,4) {$a_{v_2}$};
			\node[selector] (av3) at (2.6,4) {$a_{v_3}$};
			
			\node[layer] at (-5.2,4) {neighbor selectors};
			
			\draw[selected]
			(gu1)
			to[out=245,in=90]
			node[midway,above left,font=\scriptsize] {$1/\deg(v_1)$}
			(av1);
			
			\draw[ordinary]
			(gu1)
			to[out=295,in=100]
			(av2);
			
			\draw[ordinary]
			(gu1)
			to[out=335,in=145]
			(av3);
			
			\draw[ordinary]
			(gu2)
			to[out=245,in=80]
			(av2);
			
			\draw[selected]
			(gu2)
			to[out=295,in=90]
			node[midway,above right,font=\scriptsize] {$1/\deg(v_3)$}
			(av3);
			
			\node[gate] (gv1) at (-2.6,2.9) {$g_{v_1}$};
			\node[gate] (gv2) at (0,2.9) {$g_{v_2}$};
			\node[gate] (gv3) at (2.6,2.9) {$g_{v_3}$};
			
			\node[layer] at (-5.2,2.9) {right gates};
			
			\draw[heavy]
			(heavyRight)
			to[out=20,in=180]
			node[midway,below right,font=\scriptsize] {$1-\delta$}
			(gv1.west);
			
			\draw[heavy]
			(heavyRight)
			to[out=-3,in=190]
			(gv2.west);
			
			\draw[heavy]
			(heavyRight)
			to[out=-6,in=190]
			(gv3.west);
			
			\draw[bypass]
			(av1)
			--
			node[midway,right,font=\scriptsize] {$\delta$}
			(gv1);
			
			\draw[bypass]
			(av2)
			--
			(gv2);
			
			\draw[bypass]
			(av3)
			--
			node[midway,right,font=\scriptsize] {$\delta$}
			(gv3);
			
			\node[selector] (b1) at (-1.3,1.55) {$b_1$};
			\node[selector] (b2) at (1.3,1.55) {$b_2$};
			
			\node[layer] at (-5.2,1.55) {vertex selectors};
			
			\draw[selected]
			(gv1)
			to[out=285,in=140]
			node[midway,below left,font=\scriptsize] {$\deg(v_1)/m$}
			(b1);
			
			\draw[ordinary]
			(gv2)
			to[out=245,in=65]
			(b1);
			
			\draw[ordinary]
			(gv3)
			to[out=205,in=35]
			(b1);
			
			\draw[ordinary]
			(gv1)
			to[out=335,in=145]
			(b2);
			
			\draw[ordinary]
			(gv2)
			to[out=295,in=115]
			(b2);
			
			\draw[selected]
			(gv3)
			to[out=255,in=40]
			node[midway,below right,font=\scriptsize] {$\deg(v_3)/m$}
			(b2);
			
			\node[taxon] (x1) at (-1.3,0.35) {$x_1$};
			\node[taxon] (x2) at (1.3,0.35) {$x_2$};
			
			\draw[selected] (b1) -- (x1);
			\draw[selected] (b2) -- (x2);
			
			\node[layer] at (-5.2,0.35) {taxa};

			\draw[
			rounded corners=2pt
			]
			(5.15,5.65)
			rectangle
			(9.75,2.25);
			
			\node[
			anchor=north west,
			font=\scriptsize\bfseries
			] at (5.4,5.45) {Source graph~$G$};
			
			\node[
			font=\scriptsize\itshape
			] at (6.25,4.55) {$L$};
			
			\node[
			font=\scriptsize\itshape
			] at (8.65,4.8) {$R$};
			
			\node[
			draw,
			circle,
			minimum size=5mm,
			inner sep=0pt,
			fill=white,
			font=\scriptsize
			] (source-u1) at (6.25,4.05) {$u_1$};
			
			\node[
			draw,
			circle,
			minimum size=5mm,
			inner sep=0pt,
			fill=white,
			font=\scriptsize
			] (source-u2) at (6.25,3.25) {$u_2$};
			
			\node[
			draw,
			circle,
			minimum size=5mm,
			inner sep=0pt,
			fill=white,
			font=\scriptsize
			] (source-v1) at (8.65,4.3) {$v_1$};
			
			\node[
			draw,
			circle,
			minimum size=5mm,
			inner sep=0pt,
			fill=white,
			font=\scriptsize
			] (source-v2) at (8.65,3.65) {$v_2$};
			
			\node[
			draw,
			circle,
			minimum size=5mm,
			inner sep=0pt,
			fill=white,
			font=\scriptsize
			] (source-v3) at (8.65,3) {$v_3$};
			
			\draw[
			green!45!black,
			line width=1.5pt
			]
			(source-u1)
			--
			(source-v1);
			
			\draw[
			green!45!black,
			line width=1.5pt
			]
			(source-u2)
			--
			(source-v3);
			
			\draw[
			gray!55,
			line width=0.8pt
			]
			(source-u1)
			--
			(source-v2);
			
			\draw[
			gray!55,
			line width=0.8pt
			]
			(source-u2)
			--
			(source-v2);
			
			\draw[
			gray!55,
			line width=0.8pt
			]
			(source-u1)
			--
			(source-v3);
			
		\end{tikzpicture}
	}
	\caption{
		Illustration of the network $\Net_{\delta}$ for $E_G=\{\{u_1,v_1\},\{u_1,v_2\},\{u_1,v_3\},\{u_2,v_2\},\{u_2,v_3\}\}$ and $k=2$.
		The selection corresponds to the edges $\{u_1,v_1\}$ and~$\{u_2,v_3\}$.
		Red arcs represent paths from the heavy branch, blue arcs represent paths from the bypass branch, and green arcs represent the highlighted choices.
	}
	\label{fig:average-evaluation-reduction}
\end{figure*}

\begin{proof}
	We adapt the heavy-arc construction used by van Iersel, Jones, Schestag, Scornavacca, and Weller to prove the $\#\mathrm{P}$-hardness of evaluating average-tree phylogenetic diversity~\cite{AVGTree}.
	Their construction uses one taxon for every vertex of the source graph and therefore does not yield parameterized hardness with respect to the number of evaluated taxa.
	Moreover, it recovers the number of perfect matchings by choosing a sufficiently small probability and a sufficiently large heavy-arc weight, followed by a rounding argument.
	
	Our construction uses only~$k$ taxa.
	For a fixed source graph~$G$, the values $\AvgPDsub{\Net_\delta}(A)$ are evaluations of a polynomial in~$\delta$ of degree at most~$2k$.
	The coefficient of degree~$2k$ in $1-\AvgPDsub{\Net_\delta}(A)$ determines the number matchings of size $k$ in~$G$.
	We compute this coefficient using $2k+1$ oracle calls to~$\AvgPDsub{\Net_\delta}(A)$, followed by polynomial interpolation.
	Thus, the reduction is not a polynomial many-one reduction but a fixed-parameter Turing reduction, which suffices for our purpose.

	\proofpara{Reduction}
	We reduce from the $\#\Wh{1}$-hard problem of counting size-$k$ matchings in bipartite graphs~\cite{CurticapeanMarx2014}.
	Let $G = (L\mathbin{\dot\cup}R,E_G)$ be a bipartite graph, let $m=|E_G|$, and let $\deg(v)$ denote the degree of $v\in R$.
	We may discard isolated vertices and we may assume that $G$ is not empty.
	Consider \Cref{fig:average-evaluation-reduction} for an example of this reduction.
	
	Fix a rational number $\delta\in(0,1)$.
	We construct a rooted phylogenetic network $\Net_{\delta}$ with taxa $A=\{x_1,\ldots,x_k\}$, depending on~$\delta$.
	The root has a heavy branch and a bypass branch.
	Let $e^{\star}$ be the first arc of the heavy branch, assign weight~1 to $e^{\star}$, and assign weight~0 to every other arc.
	
	For every left vertex $u\in L$, introduce a left gate $g_u$.
	This gate chooses a parent on the heavy branch with probability $1-\delta$ and a parent on the bypass branch with probability~$\delta$.
	
	For every right vertex $v\in R$, introduce a neighbor selector $a_v$ and a right gate $g_v$.
	For every neighbor $u \in L$ of~$v \in R$, add an arc $g_u a_v$ with probability $1/\deg(v)$.
	The first parent of $g_v$ is in the heavy branch with probability~$1-\delta$ and whose second parent is $a_v$ with probability~$\delta$.
	
	Finally, for every $i\in[k]$, introduce a vertex selector~$b_i$, again being a reticulation.
	We add an arc $g_v b_i$ with probability $\deg(v)/m$, for each right vertex~$v$ and each $i\in[k]$.
	Place the taxon $x_i$ below $b_i$.
	
	The construction, in polynomial time, produces a rooted phylogenetic network of size polynomial in $|G|+k$.
	The probabilities of arcs incoming at each reticulation sum to~1:
	This is clear for the left and right gates;
	Each vertex selector has an incoming arc from each right gate~$g_v$ with probability~$\deg(v)/m$ and $\sum_{v \in R} \deg(v) = m$;
	Each neighbor selector~$a_v$ has $\deg(v)$ incoming arcs, all with probability~$1/\deg(v)$.
	
	The construction yields a network in which the right gates may have indegree~2 and large outdegree.
	We can just replace them with two connected vertices, one reticulation for the incoming arcs and a tree-vertex for the outgoing arcs, but for the sake of simplicity we keep the reduction as it is.
	If a vertex~$v \in L$ has degree~1, then~$a_v$ has one incoming arc~$g_v v$ with probability~$1$ and one outgoing arc~$v g_w$ with probability~$\delta$.
	We remove~$v$ and add an arc~$g_v g_w$ with probability~$\delta$.
	Further, we note that the constructed network does not have restricted degree, but one can consider a binary extension which adapting the inheritance probabilities.

	\proofpara{Counting size-$k$ matchings with $\Net_{\delta}$}
	Consider a switching tree~$T$ in $\Net_{\delta}$.
	In $T$, let $V_i\in R$ be the vertex associated with the parent of the vertex selector~$b_i$, and let $U_v\in \Net_G(v)$ be the vertex associated with the parent of the neighbor selector $a_v$.
	Therefore, by~$T$, we associate with taxon $x_i$ an edge $\{U_{V_i},V_i\}$.
	Define~$D=\bigl|\{V_1,\ldots,V_k\}\bigr|+\bigl|\{U_{V_1},\ldots,U_{V_k}\}\bigr|$, the number of uniquely considered vertices.
	A switching tree corresponds to a size-$k$ matching if and only if~$D=2k$.
	The heavy arc~$e^\star$ does not lie in~$T[A]$ if and only if all gates associated with the selected endpoints choose the probability-$\delta$ parent.
	
	We define the probability-generating polynomial of~$D$ by
	\begin{equation}
		\label{eq:avg-evaluation-polynomial}
		F_G(z)
		:=
		\mathbb{E}[z^D]
		=
		\sum_{d=0}^{2k}\Pr[D=d]z^d.
	\end{equation}
	Here, the expectation is over the parents of all selectors.
	Thus, the coefficient $\Pr[D=d]$ is the probability that the selected edges have exactly~$d$ distinct endpoints.
	
	Based on the selector parents, the probability that~$e^\star$ is absent equals~$\delta^D$.
	Taking the expectation over the selector outcomes therefore gives~$\Pr[e^\star\text{ does not have a path to a leaf}] = \mathbb{E}[\delta^D] = F_G(\delta)$.
	Since $e^\star$ is the only arc of positive weight, we obtain~$\AvgPDsub{\Net_\delta}(A) = \w(e^\star)-F_G(\delta) = 1-F_G(\delta)$.
	
	It remains to identify the coefficients of~$F_G$.
	The equality $D=2k$ holds exactly when the $k$ selected edges are pairwise vertex-disjoint.
	For any ordered matching $(\{\{u_1,v_1\},\ldots,\{u_k,v_k\}\})$ of size~$k$, the vertices $v_1,\ldots,v_k$ are distinct, and the probability of obtaining a switching tree producing this matching is~$\prod_{i=1}^{k} (\deg(v_i)/m) \cdot \prod_{i=1}^{k} 1/\deg(v_i) = 1/m^k$.
	Every size-$k$ matching can be ordered in $k!$ ways.
	Let $M_k(G)$ denote the number of size-$k$ matchings of $G$.
	Then~$\Pr[D=2k] = M_k(G) \cdot k! / m^k$.
	
	We evaluate $\AvgPDsub{\Net_{\delta}}(A)$ for $2k+1$ distinct rational values of $\delta\in(0,1)$.
	As $\AvgPDsub{\Net_{\delta}}(A) = 1-F_G(\delta)$, these values determine $F_G$ at $2k+1$ points, so polynomial interpolation determines $\Pr[D=2k]$, and, finally, from $\Pr[D=2k]$ we can determine $M_k(G)$.
\end{proof}

\section{Optimization of Phylogenetic Diversity}
\label{sec:optimization}
In this section, we investigate the complexity of optimizing PD values.
First, we show that \bMaxTreePD is \FPT in the budget and then show that it is unlikely that this result also holds for \bMinTreePD and \bAvgTreePD.

\paragraph*{Optimizing Max-Tree-PD is FPT.}
\label{sec:max}
We next show that \bMaxTreePD is \FPT with respect to the budget and thereby answer an open question of Holtgrefe and Schestag~\cite{HoltgrefeSchestag2026}\footnote{They asked whether \bMaxTreePD can be solved in~$\Oh^*(2^B)$ time~\cite{HoltgrefeSchestag2026}. Our algorithm shows the result for~$B \geq 14$.}.

\begin{theorem}
	\label{thm:max-tree-fpt}
	\bMaxTreePD can be solved in~$\Oh\left(13.002^{\sqrt{B}}\cdot\left(n(n+r)\log(n+r+2)\right)\right)$ time on phylogenetic networks with~$n$ taxa and~$r$ arcs incoming at reticulations.
\end{theorem}

\begin{proof}
	\proofpara{Algorithm}
	We discard taxa of cost greater than~$B$.
	For every~$c\in[B]_0$, let~$X_c:=\{x\in X\mid c(x)=c\}$ be the set of taxa of cost~$c$.
	Adding taxa cannot decrease maximum-tree phylogenetic diversity.
	Thus, we may assume that every taxon in~$X_0$ is selected.
	
	We iterate over all vectors~$\mathbf{k}=(k_1,\ldots,k_B)\in\mathbb{N}_0^B$ subject to~$\sum_{c=1}^{B}c\cdot k_c\leq B$.
	Set~$k_0:=|X_0|$.
	We discard a vector if~$k_c>|X_c|$ for some~$c\in[B]_0$.
	For every remaining vector, we compute a taxon set of maximum diversity that contains exactly~$k_c$ taxa of~$X_c$ for every~$c\in[B]_0$.
	
	Fix such a vector~$\mathbf{k}$ and let~$K:=\sum_{c=0}^{B} k_c$.
	Note that~$K\leq n$.
	We adapt the minimum-cost-flow construction of Bordewich, Semple, and Wicke~\cite[Theorem~6.1]{bordewichNetworks}.
	We retain every arc~$e$ of~$\Net$, give it capacity~1, and give it cost~$-\w(e)$.
	The root~$\rho$ is the source and add a sink~$t$.
	For every tree-vertex~$v$ of~$\Net$, add an extra arc~$\rho v$ of capacity~$K$ and cost~0.
	For every nonempty class~$X_c$, introduce a class vertex~$q_c$.
	For every taxon~$x\in X_c$, add an arc~$xq_c$ of capacity~1 and cost~0.
	Add an arc~$q_ct$ of capacity~$k_c$ and cost~0.
	See an example in \Cref{fig:max-tree-profile-flow}
	
	We compute a minimum-cost flow of value~$K$ from~$\rho$ to~$t$.
	Since all capacities and the required flow value are integral, there is an integral minimum-cost flow.
	The total capacity of the arcs~$q_ct$ is~$\sum_{c=0}^{B}k_c=K$.
	Consequently, every arc~$q_ct$ is saturated by every flow of value~$K$, so lower capacities are not needed.
	
	\begin{figure*}
		\centering
		\begin{tikzpicture}[
			yscale=.9,
			x=8mm,
			y=8mm,
			-{Latex[length=1.2mm]},
			font=\scriptsize,
			netvertex/.style={
				circle,
				draw,
				fill=white,
				minimum size=4.5mm,
				inner sep=0pt
			},
			retic/.style={
				diamond,
				draw,
				fill=orange!18,
				aspect=1.5,
				minimum size=5mm,
				inner sep=0pt
			},
			taxon/.style={
				rectangle,
				rounded corners=1.5pt,
				draw,
				fill=green!12,
				minimum width=6.5mm,
				minimum height=4.5mm,
				inner sep=1pt
			},
			class/.style={
				circle,
				draw,
				fill=blue!10,
				minimum size=6mm,
				inner sep=0pt
			},
			original/.style={
				draw=black,
				thin
			},
			extra/.style={
				draw=red!75!black,
				dashed,
				thin
			},
			terminal/.style={
				draw=blue!65!black,
				thin
			},
			panel/.style={
				font=\small\bfseries
			}
			]
			\begin{scope}[xshift=-5.8cm]
				\node[netvertex] (rhoL) at (0,6) {$\rho$};
				\node[netvertex] (aL) at (-2,5) {$a$};
				\node[netvertex] (bL) at (2,5) {$b$};
				\node[netvertex] (cL) at (-3,4) {$c$};
				\node[netvertex] (dL) at (-1,4) {$d$};
				\node[netvertex] (eL) at (2.4,4) {$e$};
				\node[retic] (rL) at (0.3,3.5) {$r$};
				\node[netvertex] (fL) at (0.3,2.6) {$f$};
				\node[netvertex] (gL) at (3,3) {$g$};
				
				\node[taxon] (x1L) at (-3.5,1.45) {$x_1$};
				\node[taxon] (x2L) at (-2.5,1.45) {$x_2$};
				\node[taxon] (x3L) at (-1.2,1.45) {$x_3$};
				\node[taxon] (x4L) at (-0.2,1.45) {$x_4$};
				\node[taxon] (x5L) at (0.8,1.45) {$x_5$};
				\node[taxon] (x6L) at (2,1.45) {$x_6$};
				\node[taxon] (x7L) at (3,1.45) {$x_7$};
				\node[taxon] (x8L) at (4,1.45) {$x_8$};
				
				\node[font=\tiny] at (-3.5,0.95) {$c=0$};
				\node[font=\tiny] at (-2.5,0.95) {$c=0$};
				\node[font=\tiny] at (-1.2,0.95) {$c=1$};
				\node[font=\tiny] at (-0.2,0.95) {$c=1$};
				\node[font=\tiny] at (0.8,0.95) {$c=1$};
				\node[font=\tiny] at (2,0.95) {$c=2$};
				\node[font=\tiny] at (3,0.95) {$c=2$};
				\node[font=\tiny] at (4,0.95) {$c=2$};
				
				\draw[original] (rhoL) -- (aL);
				\draw[original] (rhoL) -- (bL);
				\draw[original] (aL) -- (cL);
				\draw[original] (aL) -- (dL);
				\draw[original] (bL) -- (eL);
				\draw[original] (bL) -- (rL);
				\draw[original] (cL) -- (x1L);
				\draw[original] (cL) -- (x2L);
				\draw[original] (dL) -- (x3L);
				\draw[original] (dL) -- (rL);
				\draw[original] (rL) -- (fL);
				\draw[original] (fL) -- (x4L);
				\draw[original] (fL) -- (x5L);
				\draw[original] (eL) -- (x6L);
				\draw[original] (eL) -- (gL);
				\draw[original] (gL) -- (x7L);
				\draw[original] (gL) -- (x8L);
			\end{scope}
			
			\begin{scope}[xshift=3.2cm]
				\node[netvertex] (rhoR) at (0,6) {$\rho$};
				\node[netvertex] (aR) at (-2,5) {$a$};
				\node[netvertex] (bR) at (2,5) {$b$};
				\node[netvertex] (cR) at (-3,4) {$c$};
				\node[netvertex] (dR) at (-1,4) {$d$};
				\node[netvertex] (eR) at (2.4,4) {$e$};
				\node[retic] (rR) at (0.3,3.5) {$r$};
				\node[netvertex] (fR) at (0.3,2.6) {$f$};
				\node[netvertex] (gR) at (3,3) {$g$};
				
				\node[taxon] (x1R) at (-3.5,1.45) {$x_1$};
				\node[taxon] (x2R) at (-2.5,1.45) {$x_2$};
				\node[taxon] (x3R) at (-1.2,1.45) {$x_3$};
				\node[taxon] (x4R) at (-0.2,1.45) {$x_4$};
				\node[taxon] (x5R) at (0.8,1.45) {$x_5$};
				\node[taxon] (x6R) at (2,1.45) {$x_6$};
				\node[taxon] (x7R) at (3,1.45) {$x_7$};
				\node[taxon] (x8R) at (4,1.45) {$x_8$};
				
				\node[class] (q0) at (-3,0.35) {$q_0$};
				\node[class] (q1) at (-0.2,0.35) {$q_1$};
				\node[class] (q2) at (3,0.35) {$q_2$};
				\node[netvertex] (tR) at (-0.2,-0.75) {$t$};
				
				\draw[original] (rhoR) -- (aR);
				\draw[original] (rhoR) -- (bR);
				\draw[original] (aR) -- (cR);
				\draw[original] (aR) -- (dR);
				\draw[original] (bR) -- (eR);
				\draw[original] (bR) -- (rR);
				\draw[original] (cR) -- (x1R);
				\draw[original] (cR) -- (x2R);
				\draw[original] (dR) -- (x3R);
				\draw[original] (dR) -- (rR);
				\draw[original] (rR) -- (fR);
				\draw[original] (fR) -- (x4R);
				\draw[original] (fR) -- (x5R);
				\draw[original] (eR) -- (x6R);
				\draw[original] (eR) -- (gR);
				\draw[original] (gR) -- (x7R);
				\draw[original] (gR) -- (x8R);
				
				\draw[extra,bend right=23] (rhoR) to (aR);
				\draw[extra,bend left=23] (rhoR) to (bR);
				\draw[extra,bend right=38] (rhoR) to (cR);
				\draw[extra,bend right=14] (rhoR) to (dR);
				\draw[extra,bend left=3] (rhoR) to (eR);
				\draw[extra,bend left=34] (rhoR) to (fR);
				\draw[extra,bend left=54] (rhoR) to (gR);
				
				\draw[original] (x1R) -- (q0);
				\draw[original] (x2R) -- (q0);
				\draw[original] (x3R) -- (q1);
				\draw[original] (x4R) -- (q1);
				\draw[original] (x5R) -- (q1);
				\draw[original] (x6R) -- (q2);
				\draw[original] (x7R) -- (q2);
				\draw[original] (x8R) -- (q2);
				
				\draw[terminal]
				(q0)
				--
				node[pos=.55,below left] {$2$}
				(tR);
				
				\draw[terminal]
				(q1)
				--
				node[pos=.55,right] {$k_1$}
				(tR);
				
				\draw[terminal]
				(q2)
				--
				node[pos=.55,below right] {$k_2$}
				(tR);
			\end{scope}
		\end{tikzpicture}
		\caption{An illustration of the reduction to flows.
			For readability, arc weights are omitted.
			In the right network, red arcs have capacity $K$ and black arcs have capacity~1.}
		\label{fig:max-tree-profile-flow}
	\end{figure*}
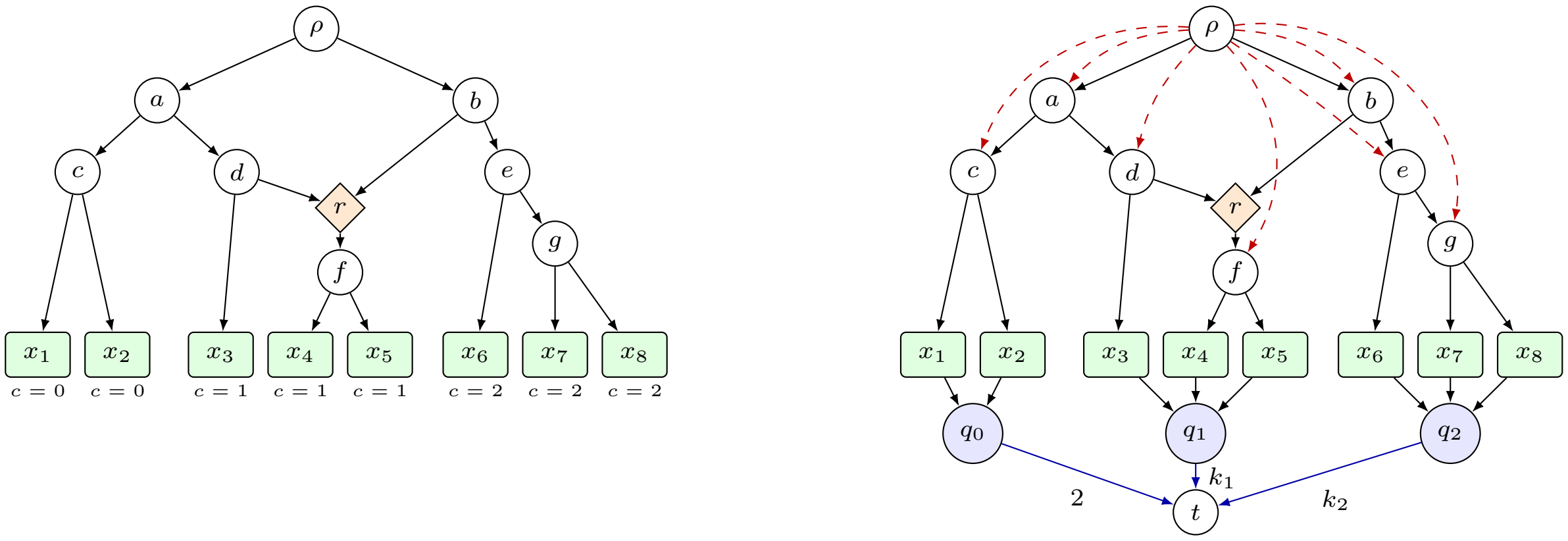
	
	\proofpara{Correctness}
	A \emph{connecting subtree} for a taxon set~$A$ is a directed subtree of~$\Net$ rooted at~$\rho$ whose leaves are the taxa in~$A$.
	Every switching induces a connecting subtree for~$A$ by taking the union of its root-to-$A$ paths.
	Conversely, every connecting subtree can be extended to a switching by choosing arbitrary incoming arcs at unused reticulations.
	Hence, $\MaxPD(A)$ is the maximum weight of a connecting subtree for~$A$.
	
	Let~$f$ be an integral flow of value~$K$ and define
	\[
	A_f
	:=
	\{x\in X\mid f(xq_c)=1\text{ for some }c\in[B]_0\},
	\]
	the set of taxa with positive outgoing flow.
	Since every arc~$q_ct$ is saturated and every arc~$xq_c$ has capacity~1, the set~$A_f$ contains~$k_c$ taxa of~$X_c$ for every~$c\in[B]_0$.
	
	Let~$S_f$ contain the arcs of~$\Net$ carrying one unit of~$f$.
	Every nonroot tree-vertex has only one incoming arc in~$\Net$.
	Moreover, at most one incoming arc of a reticulation belongs to~$S_f$, because its outgoing arc has capacity~1.
	Thus, $S_f$ is a directed forest.
	Because the flow is conserving, all maximal directed paths of~$S_f$ end in~$A_f$.
	
	We connect every component of this forest to~$\rho$ by repeatedly adding an incoming network arc to the root of the component.
	If this root is a reticulation with no incoming arc in~$S_f$, we choose any of its incoming arcs.
	Since~$\Net$ is acyclic and every vertex is reachable from~$\rho$, this process produces a connecting subtree~$T_f$ for~$A_f$ and never gives a reticulation two incoming arcs.
	All network-arc weights are nonnegative, so
	\[
	\MaxPD(A_f)
	\geq
	\w(T_f)
	\geq
	\sum_{e\in S_f}\w(e)
	=
	-\operatorname{cost}(f).
	\]
	
	Conversely, let~$A$ contain exactly~$k_c$ taxa of~$X_c$ for every~$c\in[B]_0$, and let~$T$ be a connecting subtree for~$A$.
	Send one unit of flow through every arc of~$T$ and through~$xq_c$ for every~$x\in A\cap X_c$.
	For every nonroot tree-vertex~$v$ with $\ell_v$ outgoing arcs in~$T$, send $\ell_v-1$ additional units through the extra arc~$\rho v$.
	The extra unit supplies the remaining outgoing arcs of~$v$, while every tree-vertex with one outgoing arc and every reticulation already satisfies flow conservation.
	Send~$k_c$ units through every arc~$q_ct$.
	The resulting flow is feasible, has value~$K$, and has cost~$-\w(T)$.
	
	Let~$C_{\mathbf{k}}$ be the minimum flow cost, and let~$D_{\mathbf{k}}$ be the maximum value of~$\MaxPD(A)$ over all taxon sets with vector~$\mathbf{k}$.
	The two preceding constructions give~$D_{\mathbf{k}} \geq -C_{\mathbf{k}}$ and~$C_{\mathbf{k}} \leq -D_{\mathbf{k}}$.
	Consequently, $D_{\mathbf{k}}=-C_{\mathbf{k}}$.
	Every feasible taxon set containing~$X_0$ has one of the enumerated vectors, so taking the best vector returns an optimal solution.
	
	\proofpara{Running time}
	Let~$n_{\mathrm{F}}$ and~$m_{\mathrm{F}}$ denote the numbers of vertices and arcs in the resulting flow network, respectively.
	A phylogenetic network with~$n$ taxa and~$r$ arcs incoming at reticulations has~$\Oh(n+r)$ vertices and arcs.
	There are at most~$\min\{n,B+1\}$ nonempty cost classes.
	The construction adds one vertex per nonempty class, one sink vertex, one arc per taxon, one arc per nonempty class, and one extra arc per tree-vertex.
	Consequently, $n_{\mathrm{F}}=\Oh(n+r)$ and~$m_{\mathrm{F}}=\Oh(n+r)$.
	
	We solve the flow instance using the successive shortest augmenting path algorithm with vertex potentials~\cite[Chapter~4]{AhujaMagnantiOrlin1993}.
	The initial flow network is acyclic, so initial shortest-path potentials can be computed in~$\Oh(n_{\mathrm{F}}+m_{\mathrm{F}})$ time.
	Thereafter, reduced arc costs are nonnegative, and each augmentation can be found in~$\Oh(m_{\mathrm{F}}+n_{\mathrm{F}}\log n_{\mathrm{F}})$ time.
	At most~$K\leq n$ augmentations are required.
	Thus, the network flow instance is solved in~$\Oh(n(n+r)\log(n+r+2))$ time, in addition to~$\Oh(n)$ time for preprocessing.
	It remains to bound the number of vectors~$\mathbf{k}$.
	
	For every $b \in [B]$, there is a bijection between the vectors satisfying $\sum_{c=1}^{B} c \cdot k_c = b$ and the integer partitions of $b$~\cite[Section~1.1]{Andrews1998}.
	Let $p(b)$ denote the number of integer partitions of $b$.
	Since $p(b)$ is non-decreasing, the number of vectors~$\mathbf{k}$ is at most~$\sum_{b=0}^{B} p(b)\leq (B+1) p(B)$.
	The Hardy--Ramanujan--bound gives~$p(B)\sim\frac{1}{4B\sqrt{3}}\exp\left(\pi\sqrt{\frac{2B}{3}}\right)$ as $B$ tends to infinity~\cite{HardyRamanujan1918}.
	It follows that~$(B+1)\cdot p(B) =\Oh\left(\exp\left(\pi\sqrt{\frac{2B}{3}}\right)\right)$.
	Since~$\exp\left(\pi\sqrt{\frac{2B}{3}}\right) = \left(\exp\left(\pi\sqrt{\frac{2}{3}}\right)\right)^{\sqrt{B}} < 13.002^{\sqrt{B}}$, the number of vectors~$\mathbf{k}$ is $\Oh(13.002^{\sqrt{B}})$.
	Thus, the overall running time is~$\Oh\left(13.002^{\sqrt{B}}\cdot\left(n(n+r)\log(n+r+2)\right)\right)$.
\end{proof}

\paragraph*{Min-Tree-PD and Average-Tree-PD are \Wh{1}-hard.}
\label{sec:min-hardness}
We conclude this section by showing that the other two switching-tree variants are unlikely to be \FPT when parameterized with the solution size.

\begin{theorem}
	\label{thm:min-tree-w1-hard}
	The unit-cost optimization problems \MinTreePD and \AvgTreePD are \Wh{1}-hard when parameterized by the solution size plus the threshold of diversity~$D$, even if all arc weights are in~$\{0,1\}$.
\end{theorem}

\begin{proof}
	\proofpara{Construction}
	We reduce from \IS parameterized by the solution size $k$, which is \Wh{1}-complete~\cite{cygan}.
	Recall that in \IS, we are given an undirected graph~$G$ and an integer~$k$ and the question is whether~$k$ pairwise nonadjacient vertices exist.
	Let $(G,k)$ be an instance of \IS.
	We may assume that the graph has minimum degree~2, as adding two universal vertices does not change the problem.
	
	We construct a network $\Net$ with root $\rho$.
	For each edge~$e \in E(G)$, add a vertex~$u_e$ and an arc~$\rho u_e$.
	For each vertex~$w \in V(G)$, add a taxon~$x_w$ and a vertex~$v_w$ and arcs~$v_w x_w$ as well as~$u_e v_w$ whenever~$w \in e$.
	Let each arc incident with the root have weight~1 and each other arc weight~0.
	For \AvgTreePD, assign inheritance probability $1/\deg_G(w)$ to every arc $u_e v_w$ incoming at reticulation $v_w$.
	Thus, every switching has positive probability.
	
	Finally, we set $B = D = k$.
	The construction takes polynomial time.
	
	\proofpara{Correctness}
	For every set $A\subseteq V(G)$, let $X_A\coloneqq\{x_w\mid w\in A\}$.
	For a switching $\sigma$ and a vertex $w\in V(G)$, let~$\varphi_{\sigma}(w)$ be the unique edge $e\in E(G)$ for which the switching tree $T_\sigma$ contains the arc $u_ev_w$.
	Thus, $\varphi_{\sigma}(w)$ is an edge of $G$ incident with $w$.
	
	The only positive-weight arcs on the root-to-$X_A$ paths are the arcs $\rho u_e$.
	Thus,
	\begin{equation}
		\label{eq:tree-pd-selected-edges}
		\PDsub{T_{\sigma}}(X_A)=\bigl|\{\varphi_{\sigma}(w)\mid w\in A\}\bigr|\leq |A|.
	\end{equation}
	
	Suppose first that $A$ is an independent set.
	If distinct vertices $w,w'\in A$ satisfied $e = \varphi_{\sigma}(w) = \varphi_{\sigma}(w')$, then $e$ would be incident with both~$w$ and~$w'$, implying that $ww'\in E(G)$, contradicting the independence of $A$.
	Therefore, the values $\varphi_{\sigma}(w)$ are pairwise distinct for \emph{every} switching $\sigma$.
	By \Cref{eq:tree-pd-selected-edges}, every switching $\sigma$ thus satisfies $\PDsub{T_{\sigma}}(X_A)=|A|$.
	
	Suppose now that $A$ is not independent.
	Then, there are vertices $w,w'\in A$ and an edge $e=\{w,w'\}\in E(G)$.
	Consider a switching $\sigma$ with $e = \varphi_{\sigma}(w) = \varphi_{\sigma}(w')$.
	Consequently, for this switching we have $\PDsub{T_{\sigma}}(X_A) < |A|$.
	For \AvgTreePD, this switching has positive probability.
	
	We now prove the correctness for \AvgTreePD.
	The correctness for \MinTreePD can be shown analogously.
	Again, if $G$ has an independent set $A$ of size~$k$, then every switching has PD score equal to $k$, and therefore $\AvgPD(X_A)=k$.
	Conversely, suppose that a feasible taxon set $X_A$ satisfies $\AvgPD(X_A)\geq k$.
	Every switching has PD score at most $|A|\leq k$ by \Cref{eq:tree-pd-selected-edges}, so necessarily $|A|=k$ and $\AvgPD(X_A)=k$.
	Since every reticulation arc has positive inheritance probability, every switching tree has positive probability.
	Therefore, the PD score for every switching tree at $X_A$ equals~$k$.
	If $A$ were not independent, some switching would have PD score at most $k-1$, which is a contradiction.
	Therefore, $A$ is an independent set of size $k$.
\end{proof}

We note that the construction contains vertices of large degree and arcs of weight zero.
The large-degree vertices can first be replaced by standard binary extensions using zero-weight arcs, without changing the argument.
To additionally obtain strictly positive arc weights, assign weight one to every formerly zero-weight arc and replace every formerly weight-one arc by a sufficiently large weight.
The latter modification preserves hardness when parameterized by the solution size, but the resulting diversity threshold depends on the size of the constructed network and therefore does not preserve hardness with respect to solution size plus~$D$.

\paragraph*{Optimizing Min-Tree-PD and Average-Tree-PD belong to \XP.}
In the remainder of the section, we complement the \Wh{1}-hardness results for \bMinTreePD and \bAvgTreePD with \XP-algorithms for the cases in which all taxa have positive costs.
As the evaluation versions of these problems are unlikely to be solvable in polynomial time, these results are not as trivial as they may initially appear.

\begin{proposition}
	\label{thm:min-tree-budget-xp}
	\bMinTreePD is \NP-hard even for $B=0$ when we allow nonnegative costs for taxa.
	If only positive taxon costs are allowed, then \bMinTreePD can be solved in~$\Oh^*(n^B)$ time.
\end{proposition}

\begin{proof}
	\proofpara{Cost 0}
	If every taxon has cost zero and $B=0$, then the complete taxon set~$X$ is optimal.
	The optimum value is therefore $\MinPD(X)$.
	Computing this value and checking whether it exceeds a threshold~$D$ is \NP-hard~\cite{bordewichNetworks}, which proves the first statement.
	
	\proofpara{Positive Cost}
	Now consider the case in which all taxon costs are positive integers.
	In this case, every budget-feasible set contains at most $B$ taxa.
	For every $b \in [B]_0$, iterate over all sets $Q\subseteq X$ of size $b$.
	If $c(Q)>B$, then discard~$Q$.
	Otherwise, compute $\MinPD(Q)$ using \Cref{thm:min-tree-evaluation-fpt} and retain the feasible set of maximum value.
	
	Every budget-feasible set is considered, so the algorithm returns an optimal solution.
	
	\proofpara{Running time}
	For any set of size $b$, \Cref{thm:min-tree-evaluation-fpt} gives running time~$\Oh^*(3^b)$.
	Consequently, the total evaluation time is~$\Oh^*\left(\sum_{b=0}^{B} \binom{n}{b} 3^b\right) = \Oh^*\left(n^B\right)$.
	Here, we use the fact that for every constant $\alpha>0$, we have~$
		\sum_{b=0}^{B} \binom{n}{b}\alpha^b
		\leq
		\sum_{b=0}^{B} n^b\alpha^b / b!
		\leq
		n^B\sum_{b=0}^{\infty} \alpha^b / b!
		=
		n^B \cdot e^{\alpha}.
	$
\end{proof}

\begin{proposition}
	\label{thm:avg-tree-budget-xp}
	\bAvgTreePD is $\#\mathrm{P}$-hard even for $B=0$ when nonnegative taxon costs are allowed.
	If only positive taxon costs are allowed, then \bAvgTreePD can be solved in~$\Oh^*((n(n+r))^B)$ time.
\end{proposition}

\begin{proof}
	\proofpara{Cost zero}
	If every taxon has cost zero and $B=0$, then the complete taxon set~$X$ is optimal.
	The optimum value is therefore $\AvgPD(X)$.
	Computing this value and checking whether it exceeds a threshold~$D$ is $\#\mathrm{P}$-hard~\cite{AVGTree}, which proves the first statement.
	
	\proofpara{Positive costs}
	Now suppose that every taxon has positive integer cost.
	In this case, every budget-feasible set contains at most $B$ taxa.
	For every $b\in[B]_0$, iterate over all sets $Q\subseteq X$ of size $b$.
	If $c(Q)>B$, discard~$Q$.
	Otherwise, compute $\AvgPD(Q)$ using \Cref{prop:average-tree-evaluation-xp} and retain a feasible set of maximum value.
	
	Every budget-feasible set is considered, so the algorithm returns an optimal solution.
	
	For a set of size $b$, \Cref{prop:average-tree-evaluation-xp} gives running time~$\Oh^*((n+r)^b)$.
	Consequently, the total running time is~$\Oh^*\left(\sum_{b=0}^{B}\binom{n}{b}(n+r)^b\right)=\Oh^*((n(n+r))^B)$.
\end{proof}

\section{Placement in the polynomial hierarchy}
\label{sec:sigma2p}

In this section, we classify the optimization problems in the polynomial hierarchy.
For \bMaxTreePD, \bMAPPD, and \bNetPD, \NP-completeness is evident: The problems generalize \KP and for a given set~$A$ of taxa, $c(A) \leq B$ and whether the respective PD value is above the threshold can be checked in polynomial time each~\cite{bordewichNetworks}.

For \bMinTreePD and \bAvgTreePD, we show that this is unlikely by reducing from a variant of quantified satisfiability and thereby showing that the problems are at least as hard as the problems on the second level of the polynomial hierarchy $\Sigma_2^p$.
For \bMinTreePD, this shows $\Sigma_2^p$-completeness, as for every set~$A$ of taxa the PD value can be checked by computing whether~$\mathrm{PD}_{T_\sigma}(A)\geq D$ for all switchings~$\sigma$.
As a taxon set and a switching have polynomial-size encodings, and the budget and diversity conditions can be checked in polynomial time once both objects are given, we obtain the $\Sigma_2^p$-containment.
For \bAvgTreePD, even the $\Sigma_2^p$-containment seems unlikely to us.

\begin{theorem}
	\label{thm:min-avg-tree-sigma-two-hard}
	The unit-cost versions \MinTreePD and \AvgTreePD are $\Sigma_2^p$-hard.
	For \bAvgTreePD, this remains true even if every arc has weight in~$\{0,1\}$.
\end{theorem}

\begin{proof}
	We reduce from quantified satisfiability whose instances have the form~$\Phi = \exists x_{1},\dots,x_{p}\ \forall y_{1},\dots,y_{q}\ \psi(x_{1},\dots,x_{p}, y_{1},\dots,y_{q})$, where~$\psi$ is a DNF formula.
	This problem is $\Sigma_2^p$-complete~\cite{Stockmeyer1976}.
	We briefly write~$X_\exists = \{x_{1},\dots,x_{p}\}$ and~$X_\forall = \{y_{1},\dots,y_{q}\}$.
	Thus, $p:=|X_{\exists}|$ and~$q:=|X_{\forall}|$.
	Let $\varphi:=\neg\psi$, so $\varphi$ is a CNF formula.
	Let $\mathcal{C}$ be the set of clauses of $\varphi$.
	We may assume that all variables occur at least once positively and at least once negatively.
	We may assume that $p\geq 2$, as we can otherwise add a new existential variable~$y$ and a clause~$(y \lor \lnot y)$.
	
	We provide similar reductions for \MinTreePD and \AvgTreePD.
	In order to reduce redundancy, we first provide a construction for a variant of the \SC problem which we then use twice for reducing to the desired problems.

	\proofpara{Common set cover construction}
	We first state an important preliminary construction used in both reductions before formally defining them.
	Introduce \emph{core} elements~$U_0$ containing an element~$a_z$ for each~$z\in X_{\exists}\cup X_{\forall}$ and~$a_C$ for each clause~$C$.
	For every existential variable $x\in X_{\exists}$, introduce two choice elements $d_{x,0}$ and~$d_{x,1}$.
	Let~$U := U_0 \cup \{ d_{x,0},d_{x,1} \mid x\in X_{\exists} \}$.
	
	For every variable $x\in X_{\exists}$, variable $y\in X_{\forall}$, and every $b\in\{0,1\}$, introduce the sets
	\begin{align}
		F_{x,b} := {}&
		\{a_C\mid C\in\mathcal{C}\text{ is satisfied by }x=b\}
		\cup
		\{a_x\}
		\notag\\
		&{}\cup
		\{d_{x,b}\} \qquad \text{and}\\
		F_{y,b} := {}&
		\{a_C\mid C\in\mathcal{C}\text{ is satisfied by }y=b\}
		\notag\\
		&{}\cup
		\{a_y\}.
	\end{align}
	Here, a clause is satisfied by $z=b$ if it contains the literal $z$ and $b=1$, or if it contains the literal $\neg z$ and $b=0$.
	Give every set $F_{z,b}$ weight~$\w(F_{z,b}) = 1$.
	
	For every existential variable $x\in X_{\exists}$, introduce the \emph{pair set}~$P_x := U_0\cup\{d_{x,0},d_{x,1}\}$ of weight $\w(P_{x}) = q+2$.
	Let $\mathcal{F}$ be the resulting weighted set family.
	
	For every $A\subseteq U$, let $\tau_{\mathcal{F}}(A)$ be the minimum total weight of a subfamily of $\mathcal{F}$ covering~$A$.
	Set
	\[
	\begin{aligned}
	M&:=|U_0|, & C_{\max}&:=q+2p,\\
	H&:=C_{\max}+1, & \ell(A)&:=H \cdot |A\cap U_0|+\tau_{\mathcal{F}}(A).
	\end{aligned}
	\]
	Finally, set~$B:=M+p$ and~$D_0 := M\cdot H + (p+q+1)$.
	
	We prove the following property.
	
	\thmtoappendix
	{lemma}
	{lem:min-avg-common-gap}
	{$\Phi$ is true if and only if there is a set~$A\subseteq U$ with~$|A|\leq B$ and~$\ell(A)\geq D_0$.}
	{}
	{
		{}Suppose that $\Phi$ is true, and let $\alpha$ be a witnessing assignment to the existential variables.
		Define the set~$A_\alpha := U_0 \cup \{d_{x,\alpha(x)}\mid x\in X_{\exists}\}$.
		Then $|A_\alpha|=B$ and $\ell(A_\alpha) = H \cdot |A_\alpha \cap U_0| + \tau_{\mathcal{F}}(A_\alpha)$.
		It remains to show $\tau_{\mathcal{F}}(A_\alpha)=p+q+1$, since this implies $\ell(A_\alpha) = D_0$.
		
		\begin{claim}
			$\tau_{\mathcal{F}}(A_\alpha)=p+q+1$.
		\end{claim}
		
		\begin{claimproof}
			First, one pair set $P_x$ together with the sets $F_{x',\alpha(x')}$ for the other $p-1$ existential variables covers $A_\alpha$ with weight~$q+2+(p-1)=p+q+1$.
			Therefore, $\tau_{\mathcal{F}}(A_\alpha) \leq p+q+1$.
			
			Second, any cover containing a pair set $P_x$ has weight at least~$q+2+(p-1)=p+q+1$, because it must additionally cover the selected choice element belonging to every other existential variable.
			A cover without a pair set must contain $F_{x,\alpha(x)}$ for every existential variable and at least one of $F_{y,0},F_{y,1}$ for every universal variable.
			If such a cover had weight at most $p+q$, it would contain exactly one set for every variable and would define an assignment~$\beta$ to the universal variables satisfying every clause of~$\varphi$.
			This would make $\varphi(\alpha,\beta)$ true and, by definition, $\psi(\alpha,\beta)$ false, contradicting the choice of~$\alpha$.
		\end{claimproof}
		
		Now suppose that $\Phi$ is false, and let $A\subseteq U$ satisfy $|A|\leq B$.
		The complete universe~$U$ can be covered with weight at most $C_{\max}$ by taking one pair set $P_x$ and both sets $F_{x',0}$ and~$F_{x',1}$ for every other existential variable~$x'$.
		Hence, if $A$ omits a core element~$a \in U_0$, then~$\ell(A) \leq H \cdot (M-1) + C_{\max} = HM-1 < D_0$.
		
		It remains to consider the case $U_0\subseteq A$.
		Write $S:=A\setminus U_0$, so $|S|\leq p$.
		If $S$ contains both $d_{x,0}$ and $d_{x,1}$ for some existential variable~$x$, then $P_x$ together with at most $p-2$ individual sets covers~$A$ with weight at most~$q+2+(p-2)=p+q$.
		
		Otherwise, $S$ defines a partial assignment to the existential variables.
		Extend it arbitrarily to an assignment~$\alpha$.
		Because $\Phi$ is false, there is an assignment $\beta$ to the universal variables for which $\psi(\alpha,\beta)$ is false and hence $\varphi(\alpha,\beta)$ is true.
		The $p+q$ sets corresponding to the values prescribed by $\alpha$ and $\beta$ cover $U_0$ and all elements of~$S$.
		Thus, $\tau_{\mathcal{F}}(A)\leq p+q$ and~$\ell(A) \leq MH+p+q = D_0-1$.
		This proves the lemma.
	}
	{}

	Due to space constraints, \Cref{lem:min-avg-common-gap} is proven in
	\ifAppendix
	Appendix~\ref{app:lem:min-avg-common-gap}.
	\else
	this paper's ArXiv version.
	\fi

	\proofpara{Reduction to \MinTreePD}
	Construct a network~$\Net_{\min}$ rooted at~$\rho$ with one set vertex $s_F$ for every~$F\in\mathcal{F}$ and one selector $b_e$ for every $e\in U$.
	For every~$F\in\mathcal{F}$, add an arc $\rho s_F$ of weight~$\w(F)$.
	For every~$e\in F$, add an arc $s_Fb_e$ of weight~0.
	For each~$e \in U$, place a taxon $x_e$ below $b_e$ using an arc of weight~$H$ if $e\in U_0$ and an arc of weight~0 if~$e \in U \setminus U_0$.
	The construction is illustrated in \Cref{fig:min-tree-set-cover-reduction}.
	
	\begin{figure}[t]
		\centering
		\begin{tikzpicture}[
			scale=.6,
			every node/.style={scale=.8},
			netarc/.style={-{Latex[length=2mm]},thick},
			rootvertex/.style={circle,draw,fill=gray!15,minimum size=8mm,inner sep=1pt},
			setvertex/.style={circle,draw,fill=blue!12,minimum size=8mm,inner sep=1pt},
			selector/.style={diamond,draw,fill=orange!18,aspect=1.5,minimum width=12mm,inner sep=1pt},
			taxon/.style={rectangle,rounded corners=2pt,draw,fill=green!12,minimum width=10mm,minimum height=6mm,inner sep=2pt},
			edgelabel/.style={font=\scriptsize,inner sep=1pt}
			]
			\node[rootvertex] (rho) at (0,4.2) {$\rho$};
			
			\node[setvertex] (sF) at (-3,2.5) {$s_F$};
			\node[setvertex] (sG) at (0,2.5) {$s_G$};
			\node[setvertex] (sK) at (3,2.5) {$s_K$};
			
			\node[selector] (be) at (-1.5,0.7) {$b_e$};
			\node[selector] (bep) at (1.5,0.7) {$b_{e'}$};
			
			\node[taxon,label={[font=\scriptsize]below:$e\in U_0$}] (xe) at (-1.5,-1) {$x_e$};
			\node[taxon,label={[font=\scriptsize]below:$e'\notin U_0$}] (xep) at (1.5,-1) {$x_{e'}$};
			
			\draw[netarc] (rho) -- node[edgelabel,pos=.55,above left] {$\w(F)$} (sF);
			\draw[netarc] (rho) -- node[edgelabel,pos=.3,right] {$\w(G)$} (sG);
			\draw[netarc] (rho) -- node[edgelabel,pos=.55,above right] {$\w(K)$} (sK);
			
			\draw[netarc] (sF) -- node[edgelabel,pos=.55,above right] {$0$} (be);
			\draw[netarc] (sG) -- node[edgelabel,pos=.6,above left] {$0$} (be);
			\draw[netarc] (sG) -- node[edgelabel,pos=.6,above right] {$0$} (bep);
			\draw[netarc] (sK) -- node[edgelabel,pos=.55,above left] {$0$} (bep);
			
			\draw[netarc] (be) -- node[edgelabel,left] {$H$} (xe);
			\draw[netarc] (bep) -- node[edgelabel,right] {$0$} (xep);
		\end{tikzpicture}
		\caption{This figure illustrates the reduction to \MinTreePD.
			For visibility, this is not a full reduction from quantified satisfiability.
			In the displayed incidence pattern, $e\in F\cap G$ and $e'\in G\cap K$.
			A selector retains one incoming arc and thereby assigns its element to a set containing it.
			A binary refinement and further set and element vertices are omitted.}
		\label{fig:min-tree-set-cover-reduction}
	\end{figure}
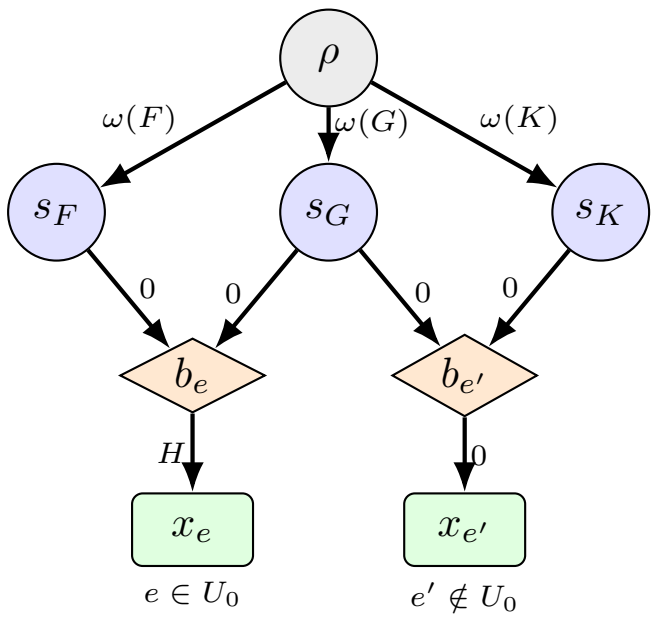
	
	Refine vertices of high indegree or outdegree into binary vertices using arcs of weight~0.
	These refinements do not change the possible root-to-taxon routes or their weights.
	Assign cost one to every taxon and use budget~$B$ and threshold~$D_0$.
	For every $A\subseteq U$, write~$\widehat A:=\{x_e\mid e\in A\}$.
	
	\begin{lemma}
		\label{lem:min-tree-reduction-correct}
		For every $A\subseteq U$, we have~$\mathrm{PD}^{\min}_{\Net_{\min}}(\widehat A) = H \cdot |A\cap U_0|+\tau_{\mathcal{F}}(A) = \ell(A)$.
	\end{lemma}
	\Cref{lem:min-avg-common-gap,lem:min-tree-reduction-correct} imply that the constructed \MinTreePD instance is a yes-instance if and only if~$\Phi$ is true.
	
	\begin{proof}
		Fix a set $A\subseteq U$ and a switching~$\sigma$ of~$\Net_{\min}$.
		For every $e\in A$, in $T_\sigma$ there is exactly one incoming arc at selector~$b_e$.
		Let it be the set vertex $s_{F_e}$ and~$e\in F_e$, by definition.
		Let~$\mathcal{F}(\sigma,A) := \{ F_e \mid e\in A, s_{F_e}b_e \in E(T_\sigma) \}$ be the family of distinct sets selected in this way.
		
		The root-to-$\widehat A$ subtree contains the incoming arc of~$x_e$ of weight~$H$ for every $e\in A\cap U_0$.
		Moreover, it contains the arc $\rho s_F$ of weight~$\w(F)$ if and only if~$F \in \mathcal{F}(\sigma,A)$.
		Since every remaining arc has weight~0, it follows that
		$$
		\mathrm{PD}_{T_\sigma}(\widehat A)
		=
		H \cdot |A\cap U_0|
		+
		\sum_{F\in\mathcal{F}(\sigma,A)}\w(F).
		$$
		
		The family $\mathcal{F}(\sigma,A)$ covers~$A$.
		Therefore, $\mathrm{PD}_{T_\sigma}(\widehat A) \geq H|A\cap U_0|+\tau_{\mathcal{F}}(A)$.
		Since this holds for every switching~$\sigma$, it gives the corresponding lower bound on $\mathrm{PD}^{\min}_{\Net_{\min}}(\widehat A)$.
		
		For the reverse inequality, let $\mathcal{C}\subseteq\mathcal{F}$ be a minimum-weight cover of~$A$.
		For every $e\in A$, choose a set $F_e\in\mathcal{C}$ containing~$e$ and select the corresponding parent of~$b_e$.
		Complete these choices arbitrarily to a switching~$\sigma$.
		Then $\mathcal{F}(\sigma,A)\subseteq\mathcal{C}$, and hence
		$$
		\mathrm{PD}_{T_\sigma}(\widehat A)
		\leq
		H|A\cap U_0|
		+
		\sum_{F\in\mathcal{C}}\w(F)
		=
		H|A\cap U_0|+\tau_{\mathcal{F}}(A).
		$$
		Together with the lower bound, this proves~$\mathrm{PD}^{\min}_{\Net_{\min}}(\widehat A) = H|A\cap U_0|+\tau_{\mathcal{F}}(A) = \ell(A)$.
		
		Because every taxon has cost one, $\widehat A$ is feasible if and only if $|A|\leq B$.
	\end{proof}
	
	\proofpara{Reduction to \AvgTreePD}
	Set~$\varepsilon:=|\mathcal{F}|^{-B}$, and~$\delta:=\frac{\varepsilon}{2}=\frac{1}{2|\mathcal{F}|^B}$.
	As in the proof of \Cref{thm:avg-tree-evaluation-sharp-w1-hard}, construct a network~$\Net_{\delta}$ whose root has a heavy branch and a bypass branch, see~\Cref{fig:avg-tree-set-cover-reduction}.
	Let~$e^\star = \rho v^\star$ be the first arc of the heavy branch and let~$v^-$ be another child of the root.
	Give~$e^\star$ weight~1 and every other arc weight~0.
	
	For every set $F\in\mathcal{F}$, introduce a chain of $\w(F)$ reticulations whose final vertex is denoted by~$s_F$.
	At every reticulation, let one parent be $v^\star$ with probability~$1-\delta$, and let the other parent be the preceding reticulation (or $v^-$ in the case of the topmost reticulation) with probability~$\delta$.
	Consequently, the path from the root to~$s_F$ avoids~$e^\star$ precisely when all $\w(F)$ reticulations choose their alternative parents.
	
	For every element $e\in U$, introduce a selector reticulation~$b_e$ with a parent $s_F$ for each~$F$ with $e\in F$.
	Let the probability of these arcs be uniform.
	If $e\notin U_0$, place the taxon~$x_e$ immediately below~$b_e$.
	If $e\in U_0$, append a private chain of~$H$ reticulations below~$b_e$ and place~$x_e$ below the output of this chain.
	Let each of these reticulations have~$v^\star$ as a parent with probability~$1-\delta$ and the other parent is the parent reticulation in the chain (or $b_e$ as first reticulation) with probability~$\delta$.
	
	The constructed network has large degree, but can be converted to a binary network.
	Assign cost~1 to every taxon and use budget~$B$.
	Set the average-diversity threshold to~$D_{\mathrm{avg}} := 1-\delta^{D_0}$.
	
	The construction has polynomial size because all set weights and~$H$ are polynomially bounded.
	Moreover, $\delta$ has $\mathcal{O}(B\log|\mathcal{F}|)$ bits, and $D_{\mathrm{avg}}$ has polynomial encoding length.
	Thus, the construction can be performed in polynomial time.
	
	\begin{figure}[t]
		\centering
		\begin{tikzpicture}[
			scale=.78,
			transform shape,
			netarc/.style={-{Latex[length=2mm]},thick},
			heavyarc/.style={-{Latex[length=2mm]},very thick},
			continuation/.style={thick,densely dotted},
			rootvertex/.style={circle,draw,fill=gray!15,minimum size=8mm,inner sep=1pt},
			treevertex/.style={circle,draw,fill=white,minimum size=3mm,inner sep=0pt},
			reticulation/.style={diamond,draw,fill=orange!18,aspect=1.8,minimum width=15mm,inner sep=1pt},
			setoutput/.style={circle,draw,fill=blue!12,minimum size=9mm,inner sep=1pt},
			selector/.style={diamond,draw,fill=yellow!20,aspect=1.6,minimum width=15mm,inner sep=1pt,align=center},
			chainbox/.style={rectangle,rounded corners=2pt,draw,fill=blue!8,minimum width=20mm,minimum height=9mm,inner sep=2pt,align=center},
			taxon/.style={rectangle,rounded corners=2pt,draw,fill=green!12,minimum width=10mm,minimum height=6mm,inner sep=2pt},
			edgelabel/.style={font=\scriptsize,inner sep=1pt},
			paneltitle/.style={font=\small\bfseries}
			]
			
			\node[rootvertex] (rho) at (0,10.9) {$\rho$};
			\node[rootvertex] (hzero) at (-1.8,10.05) {$v^\star$};
			\node[rootvertex] (bypass) at (1.8,10.05) {$v^-$};
			
			\node[reticulation] (rFone) at (0,9.05) {$r_{F,1}$};
			\node[reticulation] (rFtwo) at (0,7.8) {$r_{F,2}$};
			\node[reticulation] (rFlast) at (0,6.55) {$r_{F,\w(F)}$};
			\node[setoutput] (sF) at (0,5.25) {$s_F$};
			
			\draw[heavyarc]
			(rho)
			--
			node[edgelabel,pos=.52,above left] {$e^\star$, weight $1$}
			(hzero);
			
			\draw[netarc]
			(rho)
			--
			node[edgelabel,pos=.52,above right] {bypass arc}
			(bypass);
			
			\draw[netarc]
			(hzero)
			--
			node[edgelabel,above right] {$1-\delta$}
			(rFone.west);
			
			\draw[netarc]
			(bypass)
			--
			node[edgelabel,above left] {$\delta$}
			(rFone.east);
			
			\draw[netarc]
			(hzero)
			--
			node[edgelabel,right] {$1-\delta$}
			(rFtwo.west);
			
			\draw[netarc]
			(rFone)
			--
			node[edgelabel,above right] {$\delta$}
			(rFtwo);
			
			\draw[netarc]
			(hzero)
			--
			node[edgelabel,below left] {$1-\delta$}
			(rFlast.west);
			
			\draw[continuation]
			(rFtwo)
			--
			(rFlast);
			
			\draw[netarc] (rFlast) -- (sF);
			
			\draw[densely dashed,gray]
			(-4.1,4.55)
			--
			(4.1,4.55);
			
			\node[chainbox] (chainFone) at (-2.5,3.2)
			{$\w(F_1)$ tower};
			\node[chainbox] (chainF) at (0,3.2)
			{$\w(F)$ tower};
			\node[chainbox] (chainFd) at (2.5,3.2)
			{$\w(F_{d_e})$ tower};
			
			\node[setoutput] (sFone) at (-2.5,1.9) {$s_{F_1}$};
			\node[setoutput] (sFmiddle) at (0,1.9) {$s_F$};
			\node[setoutput] (sFd) at (2.5,1.9) {$s_{F_{d_e}}$};
			
			\draw[netarc] (chainFone) -- (sFone);
			\draw[netarc] (chainF) -- (sFmiddle);
			\draw[netarc] (chainFd) -- (sFd);
			
			\node at (1.25,3.2) {$\cdots$};
			
			\node[selector] (be) at (0,0.4) {$b_e$};
			
			\draw[netarc]
			(sFone)
			--
			node[edgelabel,pos=.55,below left] {$1/d_e$}
			(be.west);
			
			\draw[netarc]
			(sFmiddle)
			--
			node[edgelabel,right] {$1/d_e$}
			(be);
			
			\draw[netarc]
			(sFd)
			--
			node[edgelabel,pos=.55,below right] {$1/d_e$}
			(be.east);
			
			\node[chainbox] (private) at (0,-1.1)
			{$H$ reticulation chain};
			
			\node[taxon] (xe) at (0,-2.3) {$x_e$};
			
			\draw[netarc]
			(be)
			--
			node[edgelabel,above right] {$\delta$ at the first arc}
			(private);
			
			\draw[netarc] (private) -- (xe);
		\end{tikzpicture}
		\caption{An illustration of the reduction to \AvgTreePD.
			Top: a reticulation chain as used for sets~$F$ but also similarly for elements~$u \in U_0$.
			Bottom: a selector reticulation.
			All arcs other than $e^\star$ have weight~0, and binary refinements are omitted.}
		\label{fig:avg-tree-set-cover-reduction}
	\end{figure}
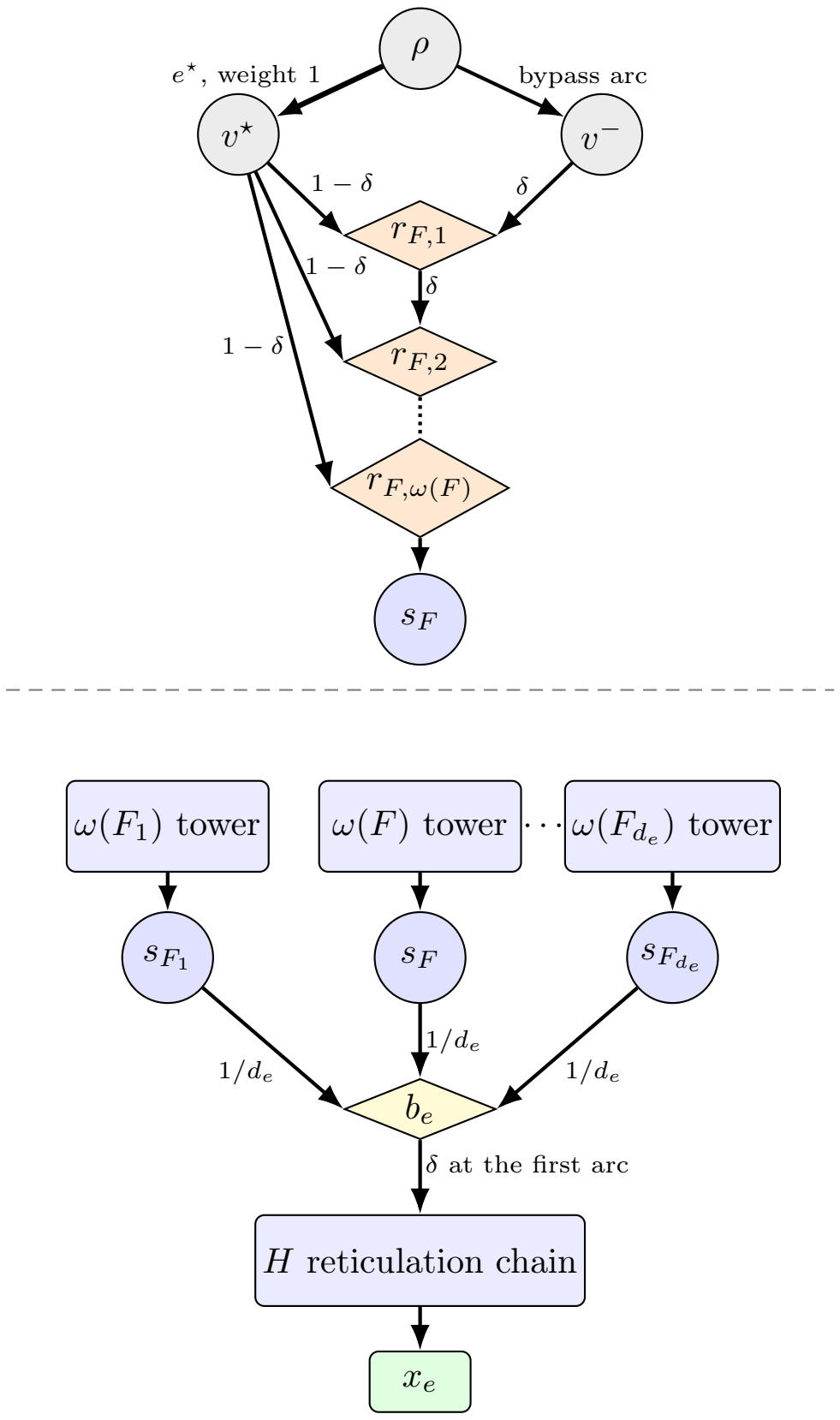

	For every $A\subseteq U$, let~$\widehat A := \{x_e\mid e\in A\}$.
	For each set~$A \subseteq U$, let~$\mathcal{T}_A$ be the family of switching trees obtained by choosing the parent of probability~$\delta$ on every reticulation that is not a selector and picking an arbitrary fixed incoming arc for each~$b_e$ with~$e \not\in A$.
	That is, only on the selector reticulations~$b_e$ with~$e \in A$ a choice is made.
	Thus, every tree in~$\mathcal{T}_A$ represents one possible collection of ``selector paths'' to the leaves.
	
	For a tree $T\in\mathcal{T}_A$, let~$\mathcal{F}(T,A)$ be the family of sets~$F\in\mathcal{F}$ so that~$s_F$ has a path in $T$ to some $x_e\in\widehat A$ and define~$L(A,T) := H \cdot |A\cap U_0| + \sum_{F\in\mathcal{F}(T,A)}\w(F)$.
	Let~$p_A(T)$ denote the probability that a random switching tree of~$\Net_{\delta}$ uses at every selector~$b_e$ with $e\in A$ the same set parent as~$T$.
	Thus~$p_A(T) = \prod_{e\in A}1/{d_e}$ where~$d_e$ is the number of sets~$F$ containing~$e$.
	
	Fix $A\subseteq U$ with $|A|\leq B$.
	We first establish the following equality.
	\begin{lemma}
		\label{lem:avg-tree-minimum-exponent}
		$\min_{T\in\mathcal{T}_A} L(A,T) = \ell(A)$.
	\end{lemma}
	\begin{claimproof}
		Fix any tree $T\in\mathcal{T}_A$.
		For every $e\in A$, the selector~$b_e$ retains a route from some set vertex~$s_{F_e}$ with $e\in F_e$.
		The vertex~$s_{F_e}$ has a path in~$T$ to the leaf~$x_e$, and hence $F_e\in\mathcal{F}(T,A)$.
		Thus, every element of~$A$ belongs to a set in~$\mathcal{F}(T,A)$, so $\mathcal{F}(T,A)$ covers~$A$.
		Consequently, $\sum_{F\in\mathcal{F}(T,A)}\w(F) \geq \tau_{\mathcal{F}}(A)$, and therefore~$L(A,T) \geq H \cdot |A\cap U_0| + \tau_{\mathcal{F}}(A) = \ell(A)$.
		
		Conversely, let $\mathcal{C}\subseteq\mathcal{F}$ be a minimum-weight cover of~$A$.
		For every $e\in A$, choose a set $F_e\in\mathcal{C}$ containing~$e$.
		There is a tree $T\in\mathcal{T}_A$ in which $s_{F_e}$ has a path to~$x_e$ for every $e\in A$.
		Then $\mathcal{F}(T,A)\subseteq\mathcal{C}$ and $\mathcal{F}(T,A)$ covers~$A$.
		It follows that~$\tau_{\mathcal{F}}(A) \leq \sum_{F\in\mathcal{F}(T,A)}\w(F) \leq \sum_{F\in\mathcal{C}}\w(F) = \tau_{\mathcal{F}}(A)$.
		Thus $L(A,T) = \ell(A)$.
	\end{claimproof}
	
	With \Cref{lem:avg-tree-minimum-exponent}, we also get
	\begin{equation}
		\label{eq:avg-tree-cover-realization}
		1-\AvgPDsub{\Net_{\delta}}(\widehat A)
		=
		\sum_{T\in\mathcal{T}_A} p_A(T)\delta^{L(A,T)},
	\end{equation}
	where $p_A(T)$ is the probability that the incoming arc of vertices~$b_e$ is also in~$T$.
	Moreover, $p_A(T) \geq |\mathcal{F}|^{-B} = \varepsilon$ for every $T\in\mathcal{T}_A$.
	
	\begin{lemma}
		\label{lem:avg-tree-reduction-correct}
		For every $A\subseteq U$ with $|A|\leq B$, we have~$\AvgPDsub{\Net_{\delta}}(\widehat A) \geq D_{\mathrm{avg}}$ if and only if~$\ell(A) \geq D_0$.
	\end{lemma}
	
	\begin{proof}
		Assume first that $\ell(A)<D_0$.
		Since $\ell(A)$ and~$D_0$ are integers, this implies~\mbox{$\ell(A) \leq D_0-1$}.
		Let $T^\star\in\mathcal{T}_A$ attain the minimum in \Cref{lem:avg-tree-minimum-exponent}.
		Then~$L(A,T^\star) = \ell(A) \leq D_0-1$.
		Because $0<\delta<1$, we obtain from \Cref{eq:avg-tree-cover-realization} that~$
		1-\AvgPDsub{\Net_{\delta}}(\widehat A) \geq
		p_A(T^\star)\delta^{L(A,T^\star)} \geq
		\varepsilon\delta^{D_0-1} =
		2\delta^{D_0}$.
		Consequently, $
		\AvgPDsub{\Net_{\delta}}(\widehat A) \leq
		1-2\delta^{D_0} <
		1-\delta^{D_0} =
		D_{\mathrm{avg}}$.
		
		Assume that $\ell(A)\geq D_0$.
		By \Cref{lem:avg-tree-minimum-exponent}, every $T\in\mathcal{T}_A$ satisfies~$L(A,T) \geq \ell(A) \geq D_0$.
		Since $0<\delta<1$, \Cref{eq:avg-tree-cover-realization} gives~$
		1-\AvgPDsub{\Net_{\delta}}(\widehat A) \leq
		\sum_{T\in\mathcal{T}_A}p_A(T)\delta^{D_0} =
		\delta^{D_0}$, where the equality uses~$\sum_{T\in\mathcal{T}_A} p_A(T) = 1$.
		It follows that~$
		\AvgPDsub{\Net_{\delta}}(\widehat A) \geq
		1-\delta^{D_0} =
		D_{\mathrm{avg}}$.
	\end{proof}
	
	By \Cref{lem:min-avg-common-gap,lem:avg-tree-reduction-correct}, we conclude that~$\Phi$ is true if and only if the constructed \bAvgTreePD instance is a yes-instance.
\end{proof}

\section{Discussion}
\label{sec:discussion}
This paper provides a complete parameterized-complexity classification of the considered phylogenetic-diversity measures when parameterized with the budget or solution size.
The main positive results are a subexponential algorithm for \bMaxTreePD and an algorithm for computing $\MinPD(A)$ in fixed-parameter time with respect to the size of $A$.
By contrast, the corresponding \MinTreePD and \AvgTreePD are $\Sigma_2^p$-hard.

The complexity of \bMaxTreePD deserves further investigation.
This problem is \NP-hard as a generalization of \KP, but it remains open whether \bMaxTreePD can be solved in pseudo-polynomial running time.
It is also open whether \bMaxTreePD admits a polynomial kernel with respect to~$B$.
For comparison, \KP admits such a kernel as a consequence of the kernel of Etscheid, Kratsch, Mnich, and Röglin for the number of items~\cite{Etscheid}:
After discarding items of weight greater than~$B$, for every weight $c\in[B]$, it suffices to retain the $\lfloor B/c\rfloor$ most profitable items.
This leaves $\Oh(B\log B)$ items overall, to which the kernel of~\cite{Etscheid} can be applied.

An important practical question is whether the algorithm from \Cref{thm:max-tree-fpt} is competitive with existing implementations, as its exponential running time factor does not depend on the complexity of the network.
Its practical performance may consequently depend primarily on the budget and the distribution of taxon costs, which may be useful on highly reticulated networks.

\newpage

\section*{AI declaration}
The author used ChatGPT to assist with language editing, to produce preliminary versions of figures, and to refine the running-time analysis of algorithms, including identifying the applicability of the Hardy--Ramanujan asymptotic formula~\cite{HardyRamanujan1918} in \Cref{thm:max-tree-fpt}.
All AI-assisted material was reviewed and verified by the author.
The author takes full responsibility for all content and its presentation.

\bibliographystyle{siamplain}
\bibliography{ref}

\ifAppendix
\newpage
\appendixproofs
\fi

\end{document}